\pdfoutput=1
\documentclass[aps,pre,superscriptaddress,twocolumn,nofootinbib,floatfix]{revtex4-2}
\usepackage[dvipsnames]{xcolor}
\usepackage{amsmath,amssymb}
\usepackage{graphicx}
\usepackage{grffile} 
\usepackage{footmisc}
\usepackage{bbold,soul}
\usepackage[normalem]{ulem}
\usepackage{lipsum}
\usepackage{enumitem}
\usepackage{tikz}
\usetikzlibrary{arrows.meta,positioning,shapes.geometric}
\usepackage{xcolor}
\usepackage{float}
\usepackage{float}
\usepackage{tikz}
 
\usepackage{hyperref}
\hypersetup{colorlinks=true, linkcolor=blue, filecolor=magenta, urlcolor=blue, citecolor=blue}

\makeatletter
\newcommand\footnoteref[1]{\protected@xdef\@thefnmark{\ref{#1}}\@footnotemark}
\makeatother

\graphicspath{{./figures/}{./}}

\newcommand{\Prob}{\mathbb{P}}
\newcommand{\IS}{\mathrm{IS}}

\newcommand{\rhoexp}{\rho_\mathrm{exp}}
\newcommand{\rhogauss}{\rho_\mathrm{gauss}}
\newcommand{\cN}{c_N}

\newcommand{\Eth}{E_\mathrm{th}}
\newcommand{\Ethcorrected}{{E}_\mathrm{IS}}

\newcommand{\Emaxtt}{E_\mathrm{max}(t/2,t)}
\newcommand{\Ea}{E_\mathrm{a}}
\newcommand{\Er}{E_\mathrm{ridge}}
\newcommand{\Ehart}{E_\mathrm{Hart}}

\newcommand{\tw}{t_\mathrm{w}}
\newcommand{\thart}{\tau_\mathrm{Hart}}
\newcommand{\telbow}{\tau_\mathrm{elbow}}
\newcommand{\tPi}{\tau_{\Pi}}
\newcommand{\tx}{\tau_{X}}
\newcommand{\ttherm}{\tau_\mathrm{therm}}

\newcommand{\PiBasin}{\Pi_\mathrm{B}}
\newcommand{\PiConf}{\Pi_\mathrm{C}}
\newcommand{\PiConfCoarse}{C_\mathrm{same}}

\newcommand{\Tentropic}{T_\mathrm{a}}
\newcommand{\TcEREM}{T_\mathrm{c}^\mathrm{(EREM)}}
\newcommand{\TcREM}{T_\mathrm{c}^\mathrm{(REM)}}
\newcommand{\bcEREM}{\beta_\mathrm{c}^\mathrm{(EREM)}}
\newcommand{\bcREM}{\beta_\mathrm{c}^\mathrm{(REM)}}

\newcommand{\ntracers}{n_{\rm sam}}

\DeclareMathOperator*{\argmin}{argmin}

\begin{document}
\title{Beyond Activation: The Emergence of Trap-Model Aging in Random Energy Models}

\author{Xin Du}
\affiliation{Widener University, One University Place, Chester PA 19013, USA}

\author{Matthew R. Carbone}
\affiliation{Computational Science Initiative, Brookhaven National Laboratory, Upton NY 11973, USA}

\author{Marco Baity-Jesi}
\email{marco.baityjesi@eawag.ch}
\affiliation{ETH Eawag, \"Uberlandstrasse 133, CH-8600 D\"ubendorf, Switzerland}

\date{\today}

\begin{abstract}
The Random Energy Model admits a rigorous asymptotic description in terms of trap-model aging, yet observing this behavior numerically remains challenging. We investigate this gap in models with Gaussian and exponential energy distributions using rejection-free dynamics and persistent on-demand storage of the quenched landscape, which allows us to simulate larger sizes and times than in previous simulations. In the Gaussian model, simulations extend beyond all measured energy-based indicators of activated dynamics, while frequent returns to previously visited configurations persist and the predicted aging limit remains unresolved. In the exponential model, the probability of occupying the same configuration at two times approaches the trap-model arcsine law more closely than basin persistence. We also distinguish several notions of threshold energy, derive the mean inherent-structure energy within a fresh-neighbor approximation, and examine the regime dependence of a dynamical threshold estimator. Our results suggest two routes to effective trap dynamics: exploration through quick long-range movement between rare low-energy basins that erases memory, and activated motion through sequences of basins with repeated returns. These findings clarify why reaching activated dynamics does not by itself establish trap-model aging, and identify the roles of observation time, recurrence, and the choice of the correlation function.
\end{abstract}

\maketitle

\section{Introduction}
Activated dynamics (or activation) includes all those processes that occur at very low temperatures in glassy systems, where the system is almost frozen but still evolves with sluggish, non-ergodic, dynamics. In practice, we define activated dynamics as the processes that happen at time scales that diverge faster than the system size.
Understanding activated dynamics is arguably one of the main open challenges in the study of supercooled liquids and glasses, since it becomes the dominant transport mechanism close to the putative glass transition, and can inform us on its very existence~\cite{arceri:20}.

While activated dynamics can consist of very different kinds of processes, the most widely studied process is barrier hopping: the system passes from one state to another by overcoming energy barriers. When these barriers are extensive, the Arrhenius law tells us that the escape times scale with the exponential of the system size. Following Ref.~\cite{carbone:22}, we call this kind of activation energy-driven, because the slowdown is purely due to the height of the energy barriers. 

Another kind of activation, entropy-driven activated dynamics, occurs when directions with lower energy are available (thus, the system is not in a minimum confined by energy barriers), but they are rare enough to be entropically disfavored~\cite{cammarota:15}. We call this entropy-driven activation. Unlike conventional energy barrier hopping, entropy-driven activation is governed by the scarcity of favorable directions in the configuration space, which can lead to non-Arrhenius relaxation with the escape time scales dependent on temperature~\cite{du:16}. It was shown that, whether energy- or entropy-driven activation dominates can depend on the model, but also on the temperature~\cite{carbone:22}.

Energetically-activated dynamics is described by the Trap Model (TM)~\cite{dyre:87,bouchaud:92}. The system hops between low-lying minima, in a fully-connected phase space, with most of the time being spent in the minima. While the TM only describes barrier-hopping activation, its predictions are useful, since they allow us to assess whether the activated dynamics of a glass can be attributed solely to barrier hopping, and to which degree different mechanisms play a role.\footnote{A model describing purely entropy-driven activation also exists, it is the funnel model~\cite{carbone:20}. We are however not aware of more realistic models of glasses being tested against the funnel model.}

In order to understand which elements in a model of glasses induce which kind of activation, we tested the TM predictions in both supercooled liquids and simpler models. The latter include the $p$-spin model~\cite{derrida:80}, a spin glass model with $p$ spins interacting simultaneously,
which informed much of the recent theory of glasses~\cite{kirkpatrick:87,charbonneau:14}; and the Random Energy Model (REM)~\cite{derrida:80}, which corresponds to the $p\to\infty$ limit of the $p$-spin model.

While it is established that models of structural glasses, such as Lennard Jones mixtures, do not have a purely barrier-driven activation~\cite{doliwa:03c,heuer:08,baityjesi:21}, the picture is less clear for simpler models. In the $p$-spin model, for which the non-activated dynamics were analytically solved long ago~\cite{cugliandolo:93}, there is still debate over the relationship between neighboring minima~\cite{ros:20,ros:21,pacco:25} and how they are visited~\cite{franz:20,charbonneau:26}, as well as whether trajectories actually pass through minimal-energy saddles or they instead prefer higher-energy paths~\cite{stariolo:19,stariolo:20,rizzo:21}.
In the Random Energy Model (REM), more results were obtained and yet gaps still remain.

The REM is a key reference model for glassy systems, which describes a random landscape on a hypercube, with Gaussian-distributed energies.
Besides its relevance for glass physics, it also describes completely different problems, such as number partitioning~\cite{bauke:04,junier:04,junier:04b}, or protein folding~\cite{bryngelson:89}.
Recently, the REM gathered renewed interest in the machine learning community, because of mappings between the REM and the carrying capacity of Modern Hopfield Networks in machine learning~\cite{lucibello:24}, and because it maps to the self-attention mechanism of transformers~\cite{giorlandino:25}.

The statics and short-time dynamics (\textit{i.e.} time scales linear in the system size) of the REM were extensively studied in the past and generally considered solved~\cite{derrida:80,derrida:81,keyes:00}.
Exponentially large time scales have instead been longer a matter of debate. 
At these time scales, in what is called the activated regime, the correspondence between the REM and the $p$-spin model breaks down~\cite{baityjesi:18c}, so studying the REM does not directly inform us on the $p$-spin model.

A series of rigorous works proved that, when time scales are exponentially long, the dynamics of the REM resembles that of the TM~\cite{benarous:02,cerny:17,gayrard:19b,gayrard:19}.
A numerical confirmation of these results came in a variation of the REM, called EREM, where the density of states is exponentially instead of Gaussian distributed~\cite{baityjesi:18}. In order to observe this correspondence, the dynamics was coarsened in terms of jumps between landscape basins instead of single configurations.

It was however not possible to numerically observe the trap-likeness of the traditional version of the REM, which has Gaussian-distributed energies. This is attributed to several reasons. First, it is hard to demonstrate numerically the trap-likeness of a model with a Gaussian density of states. In fact, even showing numerically that the Gaussian TM itself has a Trap-like behavior is non-trivial~\cite{cammarota:18}. Second, due to the absence of a simple local formula for computing the energy, exact simulations of the REM require saving in memory an exponentially large number of states, which limited previous work to system sizes $N\leq24$~\cite{baityjesi:18,carbone:22,li:26},\footnote{
Ref.~\cite{carbone:22} simulates larger $N$, but sizes $N>24$ are with an approximated dynamics which induces non-negligible corrections.
The largest size reached by Ref.~\cite{li:26} in long simulations in the low-temperature phase is $N=20$.} while it was argued that, for some typically simulated temperatures, substantially larger system sizes are needed in order for finite-size effects to become negligible~\cite{hartarsky:19}. 


Li \textit{et al.}~\cite{li:26} recently proposed a generalized TM incorporating finite-size corrections to the barrier distribution to describe deviations from standard TM predictions. This raises the question of how such finite-size descriptions connect to the rigorous asymptotic aging limit of the REM. Here we examine the roles of observation time, recurrent dynamics, and the choice of aging observable. We find that commonly used energy-based indicators of activated dynamics can be reached while substantial returns persist. These observations motivate a careful distinction between the onset of activation and the emergence of asymptotic TM aging.

\subsection*{Main contributions}
In this work, we perform an in-depth study of the dynamics of the EREM and REM. Our main contributions are:
\begin{description}[leftmargin=!]

    \item[Dynamics Implementation]
    To address the finite-size effects, argued to be a reason of the mismatch between theory and simulations, we develop an 
    efficient simulation method combining rejection-free dynamics with persistent on-demand storage of the quenched landscape. This method allows us to increase the simulated system sizes more than a factor 10 and/or the simulation time by a factor $10^9$. Accessing larger simulation sizes and times allows us to test whether conclusions drawn from much shorter trajectories survive.
    
    \item[Several time scales] 
    We measure several time scales indicating that our simulations are in the right time regime by commonly used criteria.
    Even though those criteria are met, we will estimate that much longer time scales are needed.
    We further note that the off-equilibrium dynamics of the (E)REM is governed by multiple diverging time scales, each corresponding to a different mechanism. 

   \item[Entropic vs Energetic Activation] We show that, depending on which of the two is the dominant mechanism, several observables change. This can inform the way we study glasses, from the choice of the right observable, to using the difference between observables to assess what regime the system is in.
    
    \item[Threshold energy] We study how different ways of evaluating the threshold energy can lead to different results: 
    \begin{itemize}
        \item The commonly used concept of threshold energy extended from the TM to the (E)REM may not correspond to the threshold energy defined in the $p$-spin model. We calculate the finite-size differences between the two, using a \textit{fresh-energy} approximation scheme.
        \item A method proposed to calculate the threshold energy dynamically in~\cite{hartarsky:19} indeed works, but only if the dynamics is energy-driven (\textit{i.e.} the dynamics is purely barrier-hopping). The method does not work in the entropy-driven activated regime~\cite{carbone:20,carbone:22}. It can thus be used to distinguish between the two regimes.
    \end{itemize}

    \item[Autocorrelation functions] We disentangle some previous confusion related to the definition of aging functions and how they relate to the TM. Mismatch between rigorous theory and numerics was partially due to the fact that slightly different observables were used. 

    \item[TM-likeness and renewal properties of the REM] Our results are compatible with the rigorous asymptotic trap-like limit, but show that direct numerical verification through aging functions remains obstructed by exceptionally large pre-asymptotic recurrence effects. In particular, simulations that are substantially longer than any time scale for activated dynamics that can be identified by observation of the energy are not long enough to make the dynamics renewal. 
    In the REM, even though a large number of basins is visited, the basins during the dynamics still remain correlated for very long times, and in the simulated time scales the dynamics is thus not renewal.
\end{description}

\section{Definitions}
\subsection{Trap model}
An epitome of energy-driven activated dynamics is the Trap Model (TM)~\cite{dyre:87,bouchaud:92}, which offers an extremely simplified picture of activated dynamics, where the system spends all the time in low-energy configurations, called traps, and no time at higher energy.
The energies of the traps are independent identically distributed (i.i.d.) random variables, distributed as
\begin{align}
\label{eq:rhoexp}
    \rhoexp(E) &=
    \begin{cases}
        \lambda\exp(\lambda E)&\text{if}~E\leq0\,,\\
        0&\text{if}~E>0\,,
    \end{cases}\\[2ex]
\label{eq:rhogauss}
    \rhogauss(E) &= \frac1{\sqrt{2\pi N}} \exp\left(-  \frac{E^2}{2N}\right)\,,
\end{align}
$\lambda>0$ is a rescaling factor which we will set to $\lambda\stackrel{!}{=}1$. Depending on whether $\rhoexp(E)$ or $\rhogauss(E)$ is used, we speak of exponential or Gaussian TM.
The original definition of the TM used $\rhoexp(E)$.

The dynamics of the TM consists of instantaneous hops among traps, 
with an Arrhenius mean residence time
\begin{equation}
    \tau = \tau_0\exp\left(-\beta(E-\Eth)\right)\,,
\end{equation}
where $\tau_0$ is a microscopic time scale and we defined the inverse temperature $\beta=\tfrac{1}{T}$. To leave a trap, the system needs to reach a fixed threshold energy, $\Eth=0$, after which it can fall into any trap in the system with equal probability.
Despite its simplicity, the model reveals non-trivial dynamics, with a weak ergodicity breaking transition, where although any configuration can be reached, the time required to explore the full phase space diverges, rendering the system effectively non-ergodic.

\subsubsection{Behavior of the TM}
Although it was shown that the TM dynamics is too simple to faithfully represent activation in models of supercooled liquids~\cite{doliwa:03c,heuer:08,baityjesi:21}, it provides explicit predictions about how several observables should behave under a specific picture of activated dynamics, thus guiding the interpretation of numerical simulations.

Four key features stem from the TM.
The first is that the average energy $E(t)$ decreases logarithmically, as
\begin{equation}
    E(t) \sim -T\ln(t)\,.
\end{equation}
The second prediction is about the trapping time distribution, \textit{i.e.} the mean residence times $\tau$ spent in each trap, which should read~\cite{baityjesi:18}
\begin{align}
    \psi^\mathrm{ETM}(\tau)&=\frac{\lambda T}{\tau}\left(\frac{\tau}{\tau_0}\right)^{-\lambda T} \sim \frac{1}{\tau^{1+\lambda T}},\quad\tau\gg1,
    \label{eq:psi-ETM}\\[2ex]
    \psi^\mathrm{GTM}(\tau)&=\frac{T}{\tau\sqrt{2\pi N}}\exp\left(-\frac{T^2}{2N}\log\left(\frac{\tau}{\tau_0}\right)^2\right).
    \label{eq:psi-GTM}
\end{align}
respectively in the exponential [Eq.~\eqref{eq:psi-ETM}] and Gaussian TM [Eq.~\eqref{eq:psi-GTM}].

The main hallmark of TM-like activation is however the long-time behavior of the aging function. The aging function $\Pi(\tw, \tw+t)$ is defined as the probability of not leaving a \textit{trap} during the time interval $[\tw, \tw+t]$. This is found to depend only on $\omega=t/\tw$, and on the reduced temperature $x$~\cite{bouchaud:92},
\begin{align}
\label{eq:arcsin-ETM}
    \lim_{\substack{\tw\to\infty\\t/\tw=\omega}}&
    \Pi^\mathrm{ETM}(\tw, \tw+t) = H_x(\omega)\,,\\[2ex]
\label{eq:arcsin-GTM}
\lim_{\substack{\tw\to\infty\\t/\tw=\omega}}& \lim_{N\to\infty} 
    \Pi^\mathrm{GTM}\left(e^{\gamma N}\tw, e^{\gamma N}(\tw+t)\right) = H_x(\omega)\,,
\end{align}
with $\gamma>0$ being a constant defining an exponential time scale $e^{\gamma N}$.
The reduced temperature is $x=\lambda T$ in the ETM and $x=\gamma/\beta^2$ in the GTM,
and
\begin{equation}\label{eq:arcsin}
    H_x(\omega) = \frac{\sin(\pi x)}{\pi}\int_{\omega}^\infty \frac{du}{(1+u)u^x}\,.
\end{equation}
This result is called the \textit{arcsine law}.\\

Finally, the fourth property expected in an effectively TM-like model is that the dynamics be \textit{renewal}, which means that every time the system leaves a trap, the system loses memory of its past and any new trap can be reached with equal probability in a negligible time. Clearly, this depends on finding a suitable definition of what a trap is, once the system of study changes.

\subsection{Random Energy Models}
The Random Energy Model (REM) is a simple spin-glass model introduced by B. Derrida in 1980~\cite{derrida:80}. It provides a theoretical framework for understanding the statistical mechanics of disordered systems. 

It describes a system with $N$ spins, where each spin can be in one of two states: $+1$ or $-1$. Thus, the total number of possible spin configurations is $2^N$. 
Note that, unlike the TM, where all the configurations were connected to each other, each configuration in the REM is only connected to $N$ neighbors, each reachable by flipping one spin.
Each configuration $i$ ($i = 1, 2, \ldots, 2^N$) is assigned an energy $E_i$, a random variable which is fixed throughout the system's existence. 
In the REM, the energies $\{E_i\}$ are assumed to be i.i.d. from the distribution $\rhogauss(E)$.
We also consider a variant of the REM, which we call EREM, where the energies are sampled from $\rhoexp(E)$.

\subsubsection{Behavior of the REM}
In the REM, the free energy exhibits a phase transition at a critical temperature~\cite{derrida:80}\footnote{Note that $\rhogauss(E)$ is slightly different from the one defined in Ref.~\cite{derrida:80}, and this results in a rescaling of $\TcREM$ by a factor $\sqrt{2}$.}
\begin{equation}\label{eq:crit-temp-REM}
    \TcREM= \frac{1}{\bcREM}=\frac{1}{\sqrt{2\log(2)}}
    \approx 0.849,
\end{equation}
where we also defined the inverse critical temperature of the REM, $\bcREM\approx1.177$.
Below $\TcREM$, the system is in a frozen phase with only few configurations contributing to the partition function, and above which the system is in a high-temperature phase where many configurations contribute.

In the EREM,
\begin{equation}\label{eq:crit-temp-EREM}
    \TcEREM= \frac{1}{\bcEREM}=\frac1\lambda\,,
\end{equation}
so since we set $\lambda=1$, we have a high-temperature paramagnetic phase for $T>1$, and a low-temperature phase where the equilibrium measure is dominated by low-energy configurations.\\

\subparagraph{Entropy- vs Energy-Driven Activation}
The low-temperature phase of the EREM is further separated in two off-equilibrium phases~\cite{carbone:22}. For $T<\Tentropic=\tfrac12$, the dynamics are energy driven and consist of barrier hopping between deep traps.
For $\Tentropic<T<\TcEREM$, the dynamics is driven by entropic barriers, meaning that the system visits many high-energy configurations because the low-energy configurations are entropically disfavored (they are hard to find)~\cite{cammarota:15}.

In the REM, instead, there is no entropy-driven phase~\cite{carbone:22}.


\subsection{Threshold Energy and Traps}
The concept of threshold energy needs to be translated from the TM to the (E)REM.
Ref.~\cite{baityjesi:18} identifies the threshold energy $\Eth$ in the (E)REM as the leading contribution to ``the average minimum energy [$\ldots$] that can be reached from any configuration in a single dynamical step. With this choice, almost all the neighbours of any configuration are typically at $E>\Eth$.". In the REM, this results in~\cite{baityjesi:18}
\begin{equation}\label{eq:eth-GREM}
\Eth^\mathrm{(REM)}=-\sqrt{2N\log(N)}\,,
\end{equation}
while in the EREM it gives
\begin{equation}\label{eq:eth-EREM}
\Eth^\mathrm{(EREM)}=-\log(N)\,.
\end{equation}
Ref.~\cite{baityjesi:18}  then proceeds to identify traps dynamically, as all the configurations that are consecutively visited along the dynamics, while maintaining $E<\Eth$. Since we will later see that this definition of trap does not correspond to what the TM indicates, we will use the term \textit{basin} for collections of configurations identified in this way.\\
Note that, with this definition: (i) basins are not isolated configurations; and (ii) the threshold energy is different from the typical energy reached if one minimizes the energy from a random configuration, which is a typical feature of $\Eth$ in models like the $p$-spin~\cite{cugliandolo:93}, where the concept of threshold comes from.

We show this in App.~\ref{app:eth-correction}, where we also calculate the inherent structure energy $\Ethcorrected$, as the typical energy reached by minimizing through steepest descent from a configuration uniformly chosen at random. By using a \textit{fresh-neighbor approximation}, \textit{i.e.} that at each minimization step the energies are sampled anew, we obtain
\begin{align}
\label{eq:eth-corrected-EREM}
\Ethcorrected^\mathrm{(EREM)}=&\int_0^1
 \log\!\left(1-q^{\frac{1}{N}}\right)q e^q\,dq\,,\\
\label{eq:eth-corrected-GREM}
\Ethcorrected^\mathrm{(REM)}
 =&-\sqrt{2N}\int_0^1
 \text{erfc}^{-1}\!\left(2-2q^{1/N}\right)q e^q\,dq\,\,,
\end{align}
where $\text{erfc}^{-1}$ is the inverse complementary error function.
In App.~\ref{app:eth-correction} one can see that $\tfrac{\Eth}{\Ethcorrected}\to1$ when $N\to\infty$.
We will however see that, in the range of usually simulated systems, the difference between $\Eth$ and $\Ethcorrected$ is sizable in the EREM and small in the REM.

\subsection{Connection to the TM}
We now revise previous evidence linking the REM to the TM with Gaussian-distributed energies, and the EREM to the TM with exponentially-distributed energies.

\subsubsection{Connection between REM and TM}
The connection between the REM and the TM is an asymptotic statement about dynamics observed on exponentially long time scales. 
In the REM, many fast moves near the threshold may contribute little to the elapsed time, while a single visit to a deep configuration may account for most of it.
It is therefore useful to express it in terms of the clock process, as done by~\textcite{gayrard:16}. Let $Y_k$ be the configuration reached after the $k^\mathrm{th}$ transition, and let $\Delta t_k$ be the time spent there until the next transition. The clock
\begin{equation}
    S_N(m)=\sum_{k=0}^{m-1}\Delta t_k
    \label{eq:clock-process}
\end{equation}
is the physical time elapsed during the first $m$ transitions. Thus, $Y_k$ describes where the dynamics goes, while $S_N$ describes how fast it moves along that path. 

The microscopic clock still resolves excursions near the threshold and frequent returns to recently visited configurations. 
To obtain the TM limit, Gayrard’s construction groups consecutive pieces of the trajectory into blocks and adds their contributions to the elapsed time. Physically, this suggests that the effective traps of the asymptotic TM need not coincide with individual configurations. This is a motivation for Ref.~\cite{baityjesi:18} to define basins as all the consecutive configurations until $\Eth$ is crossed.\footnote{In Ref.~\cite{baityjesi:18} these basins are deemed to be the equivalent of the traps. We here maintain the distinction between basins and traps. As we will see, it is not easy to identify what a trap corresponds to in the REM.}

For the Gaussian REM, let
\begin{equation}
    \tau_N(i)=e^{-\beta E_i}
\end{equation}
be the Boltzmann weight of configuration $i$. In the TM, $\tau_N(i)$ would also be the mean holding time at $i$. This equality does not hold exactly for Metropolis dynamics in the REM, where the holding time also depends on the energies of the neighboring configurations; nevertheless, since the energies in the REM are centered around 0, $\tau_N(i)$ sets its leading exponential scale and enters the corresponding clock construction.

The physical observation scale $\cN$ is defined by
\begin{equation}
    2^{\varepsilon N}\,
    \mathbb{P}\!\left[\tau_N(i)\geq \cN\right]=1,
    \qquad 0<\varepsilon<1.
    \label{eq:observation-scale}
\end{equation}
This is an extreme-value definition: among $2^{\varepsilon N}$ independently sampled configurations, one expects a number of order one to have Boltzmann weight at least $\cN$. Thus, $\varepsilon$ labels a family of increasingly deep energy levels and associated exponential time scales. At this stage, the definition does not imply that faster transitions can be neglected. That conclusion follows from the convergence of the blocked clock process~\cite{gayrard:16,gayrard:19b}. Gaussian tail estimates give
\begin{equation}
    \begin{aligned}
        \log \cN&=\beta\beta_c(\varepsilon)N+O(\log N),\\
        \beta_c(\varepsilon)&=\sqrt{2\varepsilon\log 2},
        &x(\varepsilon)&=\frac{\beta_c(\varepsilon)}{\beta}.
    \end{aligned}
    \label{eq:clock-scale}
\end{equation}

For single-spin-flip Metropolis dynamics, Gayrard proved that, when $\beta>\beta_c(\varepsilon)$, the appropriately blocked clock, rescaled by $\cN$, converges to an $x(\varepsilon)$-stable subordinator~\cite{gayrard:19b}. The blocking groups nearby pieces of the trajectory, including short excursions and returns. In the limit, their short-time contributions vanish, while the few long trapping events remain as transitions of the limiting clock. Together with a separate control of the exploration process, this gives that the aging function $\PiConfCoarse$ converges to
\begin{equation}
    \lim_{N\to\infty}
    \PiConfCoarse\!\left(\cN\tw,\cN(\tw+t)\right)
    =H_{x(\varepsilon)}\!\left(\frac{t}{\tw}\right),
    \label{eq:REM-arcsine}
\end{equation}
where $H_x$ is defined in Eq.~\eqref{eq:arcsin} and $t,\tw>0$ stay fixed (note that the argument of $\PiConfCoarse$ still diverges). In its formulation, $\PiConfCoarse(\cN\tw,\cN(\tw+t))$ asks whether the configurations at the two endpoints at times $\cN\tw$ and $\cN(\tw+t)$ are equal: the dynamics may leave a configuration and return to it in between.

The rigorous result therefore concerns a coarse-grained clock and does not identify its blocks with individual traps at finite $N$. Physically, it shows that TM-like aging can emerge asymptotically even when the microscopic dynamics remains recurrent and non-renewal on shorter scales.

From the side of numerics, it was possible to show that the evolution of $E(t)$ in the REM, as well as the trapping time distribution $\psi^\mathrm{REM}(\tau)$ (where the trapping time $\tau$ is defined as the time spent in a basin), correspond to a TM-like behavior, but it was not possible to confirm Eq.~\eqref{eq:REM-arcsine}~\cite{baityjesi:18}. Non renewal behavior was observed, due to the system returning to recently visited configurations. In fact, the non-renewal behavior decreased when grouping together subsequent returns into the same basin.

\subsubsection{Connection between EREM and TM}
Numerically, the correspondence between EREM and TM is simpler to show, since it does not involve a slowing-down clock process and a single exponential time scale is in play, which implies that the aging functions end up having a simpler form [Eq.~\eqref{eq:arcsin-ETM}].

It was shown that persistence at the level of individual configurations (\textit{i.e.} the probability of not leaving a configuration) does not approach the TM prediction, whereas a basin persistence obtained by grouping configurations visited below $\Eth$ displays the expected arcsine-law limit at sufficiently long times~\cite{baityjesi:18}. Nevertheless, consecutive basin visits remain correlated and immediate returns to a previously visited configuration or basin are common (though less common than in the REM). 

In Sec.~\ref{sec:results}, we will show that, despite the overall conclusions being correct, they relied on a definition of aging function, which does not take into account returns to previously visited basins, and has an asymptotic bias at lower temperatures.

\section{Observables}\label{sec:obs}
 Here we describe the relevant quantities that we measure in our simulations. For each of the simulated parameters, we ran $\ntracers$ simulations, each starting from a configuration uniformly chosen at random, each in a system with a different realization of the energies
(Tab.~\ref{tab:simulations} in App.~\ref{app:sim}).

\subsection{Energies}
\subsubsection{Instantaneous Energy}
We measure the instantaneous energy at time $t$, averaged over $\ntracers$ trajectories. We have some expectations about how this observable should behave.\\

\paragraph{Long times}
In the TM, most of the time is spent in the deepest visited trap, so the time scale $\tau$ dominating the dynamics will the time required to escape that trap, which is regulated by the Arrhenius law, $\tau\sim\exp(\beta[\Eth-E(\tau)])$. One can invert this relationship, to see that the typical energy when a time $t$ has elapsed is
\begin{equation}\label{eq:et-act}
 E(t) \sim -T\log(t)\,.
\end{equation}
\paragraph{Short times}
Eq.~\eqref{eq:et-act} 
is expected to hold in the aging regime, where most of the elapsed time is spent in the deepest traps encountered by the dynamics. Before the first local minimum is reached, however, the system's evolution is essentially temperature independent~\cite{crisanti:00}: upward moves are strongly suppressed and the system searches for configurations of successively lower energy. This initial regime can be described by a record-statistics argument~\cite{hartarsky:19}. 
If $M(t)$ denotes the effective number of statistically fresh energy levels tested by time $t$, the typical lowest energy reached satisfies $F(E(t))\sim \frac{1}{M(t)}$, where 
\begin{equation}\label{eq:cumulative}
F(E)=\int_{-\infty}^{E}\rho(E')\,dE'    
\end{equation}
is the cumulative function of $\rho(E)$.
Since proposals occur at an $\mathcal{O}(1)$ rate, $M(t)$ is proportional to $t$ up to a non-universal microscopic factor.

For the EREM, $F(E)=e^{\lambda E}$, so the short-time dynamics is described by
\begin{equation}\label{eq:et-diff-erem}
    E_{\mathrm{EREM}}(t)=-\frac{1}{\lambda}\log t+\mathcal{O}(1)\,,
\end{equation}
as was already previously shown~\cite{hartarsky:19,tapias:20}.
For the REM, we have $F(E)=\frac{1}{2}\operatorname{erfc}\!\left(-\frac{E}{\sqrt{2N}}\right)$, which gives 
\begin{equation}\label{eq:et-diff-rem}
E_{\mathrm{REM}}(t)=-\sqrt{2N}\operatorname{erfc}^{-1}\!\left(\frac{2}{t}\right)\stackrel{t\to\infty}{\sim}-\sqrt{2N\log t}~\,,    
\end{equation}
where $\operatorname{erfc}^{-1}$ is the inverse complementary error function and the last expression neglects a $\log\log t$ correction to Gaussian extreme-value statistics. Also, note that it requires $t$ diverging in a regime where $t\sim N$.
These laws apply during the downhill-search regime, $1\ll t\lesssim \mathcal{O}(N)$. Indeed, evaluating them at $t\sim N$ gives $E_{\mathrm{EREM}}\sim-\log N$ and $E_{\mathrm{REM}}\sim-\sqrt{2N\log N}$, consistently with the corresponding threshold-energy scales. The crossover to Eq.~\eqref{eq:et-act} occurs once the system has reached a local minimum and activated escape begins.

\subsubsection{Threshold Energy}
We calculate the threshold energy $\Eth$ through the analytical expressions provided in Eqs.~\eqref{eq:eth-GREM} and~\eqref{eq:eth-EREM}, which were also used in Ref.~\cite{baityjesi:18}. $\Eth$ defines the typical energy at which at least one neighbor is available.

Since, in the literature of glassy systems, the threshold energy also indicates the energy reached after an instant steepest descent minimization (a quench) from a random configuration, we also use this definition. The energy obtained in this manner is $\Ethcorrected$, and we calculate it through Eqs.~\eqref{eq:eth-corrected-EREM} and~\eqref{eq:eth-corrected-GREM}, which are analytical expressions which make use of the fresh-neighbor approximation.

\subsubsection{Ridge Energy}
The ridge energy $\Er$ is defined as the highest reached energy between two subsequent energy basins. It was shown that in the EREM, $\Er$ can be used as an effective order parameter to identify the transition from an entropy-driven activation at high temperatures, to an energy-driven activation at low temperature~\cite{carbone:22}.
In cases where thermal fluctuations are low enough and the dynamics are energy-driven, $\Er$ should be reasonably close to $\Eth$.

\subsubsection{Maximum Energy}
The quantity $\Emaxtt$ is the maximum visited energy in the time interval $[t/2,t]$. In Ref.~\cite{hartarsky:19} it is argued that this quantity has a single minimum, at an energy 
\begin{equation}\label{eq:E-hartarsky}
 \Ehart = \min_t \left[\Emaxtt\right]\,.
\end{equation}
Ref.~\cite{hartarsky:19} argues that in the thermodynamic limit $\Ehart$ corresponds to the threshold energy $\Eth$.
The minimum is argued to separate two dynamical regimes~\cite{hartarsky:19}. At early times, the moving window $[t/2,t]$ progressively excludes the high-energy configurations visited at the very beginning, and $\Emaxtt$ decreases. At later times, the system is stuck in a local minimum.
Activated exits from increasingly deep minima produce rare upward excursions, causing the maximum to increase again. The minimum therefore marks the crossover between downhill relaxation and the appearance of activated energy records.
Since the overwhelming majority of the local minima is at the threshold~\cite{baityjesi:18c}, the minimum of $\Emaxtt$ should be at the threshold energy.
Note that, in Ref.~\cite{hartarsky:19} it is argued that it identifies $\Eth$, but an estimate of the inherent structure energy, such as $\Ethcorrected$, is more suitable.

This relationship was quantitatively verified through numerical simulations in the $p$-spin model with $p=3$, while the numerical confirmation was only qualitative in the REM~\cite{hartarsky:19}.\\

\subsection{Time Scales}
We measure several time scales, that inform us about whether our simulations are long enough to describe activated dynamics. These time scales are the ones typically used to assess whether the simulations are long-enough to capture the out-of-equilibrium processes of the (E)REM, while staying away from thermalization.



\subsubsection{Switch to activation}
We can observe when activated dynamics sets in, by focusing on the regime switch, from $E(t)$ being dominated by Eqs.~\eqref{eq:et-diff-erem} or~\eqref{eq:et-diff-rem}, to Eq.~\eqref{eq:et-act}. This results in an elbow in $E(t)$ on a log scale, which we measure as the point of maximum curvature of the $E(t)$ function. We call $\telbow$ the time at which this occurs.

\subsubsection{Crossing the threshold}
The onset of activation should also occur once the average energy is lower than the threshold energy, since this means that the dynamics must hop barriers. We thus define as $\tau_\mathrm{th}$ the time required to cross the threshold energy $\Eth$. 

\subsubsection{Reaching extensive energies}
Since the threshold energy is subextensive ($\lim_{N\to\infty}\tfrac{\Eth}{N}=0$), we also measure the time required to reach energies of order $N$. Specifically, we call $\tx$ the time required to reach $\tfrac{E(t)}{N}=X$.
We measure $\tau_{-0.3}$ in the EREM, and $\tau_{-0.6}$ in the REM.

\subsubsection{Hartarsky time}
Since, according to Ref.~\cite{hartarsky:19}, the minimum of $\Emaxtt$ identifies the threshold energy, we measure the time $\thart$ required for this to happen,\footnote{In Ref.~\cite{hartarsky:19}, this is time is called $t_3$.} as a signature of activated dynamics becoming predominant:
\begin{equation}\label{eq:t-hartarsky}
\thart = \argmin_t \Emaxtt\,.
\end{equation}
The minimization is performed on the ensemble-averaged trajectory.

\subsubsection{Thermalization time}
Since in the (E)REM the only relevant 1-time observable is the energy, we say that when $E(t)$ becomes constant, the system has operationally thermalized.
We therefore call $\ttherm$ the time at which this happens.

\subsection{Aging Functions}\label{sec:aging-function-definition}
In the TM, the aging function $\Pi(\tw,\tw+t)$ is defined as the probability of not changing trap in the time interval $[\tw,\tw+t]$, and it follows the arcsine law [Eq. \eqref{eq:arcsin-ETM}].

However, in the TM, each configuration is representing what in other models would be at the bottom of a collection of configurations. Therefore, in Ref.~\cite{baityjesi:18} it was suggested to redefine the aging function in terms of basins. Following~\cite{cammarota:15}, they defined basins dynamically as all the configurations visited while remaining below $\Eth$, and $\Pi_B(\tw,\tw+t)$ as the probability of not leaving a basin in the time interval $[\tw,\tw+t]$. It was found that this provides a better match with the TM than using the probability of not changing configuration, $\Pi_C(\tw,\tw+t)$.

Yet, also when described in terms of basins, the dynamics of the (E)REM is non-renewal, because the system tends to return to recently visited basins. Ref.~\cite{baityjesi:18} shows that grouping recurrent visits to the same basin reduces deviations from renewal dynamics. This suggests a better way of defining the aging functions in the (E)REM, that was however not suggested in Ref.~\cite{baityjesi:18}. We use definition of the aging of Ref.~\cite{gayrard:19b}, as $\PiConfCoarse(\tw,\tw+t)$ as the probability of being in the same configuration\footnote{In principle, one could also use the probability of being in the same basin. 
In the energy-driven regime, where the residence time is expected to be dominated by the lowest-energy configuration of a basin, these two observables may become approximately equivalent.} at times $\tw$ and $\tw+t$. 

To summarize, we compute the following aging functions:
\begin{itemize}
    \item $\PiConf(\tw,\tw+t)$: probability of not changing configuration. This is shown in~\cite{baityjesi:18} not to lead to trap-like limits [Eqs.~\eqref{eq:arcsin-ETM} and~\eqref{eq:arcsin-GTM}], in agreement with the intuition that configurations and traps are different objects.
    \item $\PiBasin(\tw,\tw+t)$ probability of not changing basin. This is claimed in~\cite{baityjesi:18} to lead to trap-like limits in the EREM if one waits long enough.
    \item $\PiConfCoarse(\tw,\tw+t)$ probability of being in the same configuration. This function is proved to converge to the arcsine law~\cite{gayrard:19b}, but to our knowledge was not studied numerically until now.
\end{itemize}
Note that $\PiBasin$ depends on the definition of the energy at which one says that the basin is abandoned. This could be estimated in multiple ways (\textit{e.g.} through $\Eth$, $\Ethcorrected$, $\Ehart$, or even the attractor energy $\Ea$ defined in Ref.~\cite{carbone:22}). Here, we only use $\Eth$, in accordance with previous literature~\cite{baityjesi:18}.


\section{Simulation Algorithm}


We simulate continuous-time single-spin-flip Metropolis dynamics with transition rates
\begin{equation}
    w(\sigma^{(j)}\to\sigma^{(i)})
=\frac{1}{N}\min\!\left\{1, \exp[-\beta(E^{(i)}-E^{(j)})]\right\}\,,
\end{equation}
where configurations $\sigma^{(i)}$ and $\sigma^{(j)}$ must be nearest neighbors for the transition to be allowed.
Since, in the (E)REM, the energy is not a deterministic function of the spin configuration, previous studies generated the full set of energies on the hypercube before the dynamics started. This caused a high memory usage and limited the size to $N\leq24$, since storing $2^N$ configurations can quickly deplete the cache.\\

In comparison with Refs.~\cite{baityjesi:18,carbone:22}, we apply the following improvements:
\begin{description}[leftmargin=!]
    \item[Stacking] Instead of generating all the configurations beforehand, we generate them on the go, adding them to a stack, which keeps track of the relationship between neighbors. This allows us to simulate virtually any system sizes, replacing the bottleneck on system size with a new bottleneck: the length of the simulation, which needs to be long enough for the relevant phenomena to kick in.
    This implementation is exact as long as the cache is not depleted (the cache includes all visited configurations and their neighbors).
    In App.~\ref{app:cache}, we show that the cache never saturates in our runs, so our algorithm exactly reproduces continuous-time Monte Carlo dynamics. This also indicates that typical simulations only visit a small fraction of the total available phase space.
    \item[Gillespie] We implement a Stochastic Simulation Algorithm, also known as Gillespie~\cite{gillespie:76}. This algorithm improves standard Monte Carlo dynamics by coarsening all rejections into a single move. At each step, it is estimated what the next accepted move will be, and the simulation clock is moved by the amount of time needed for that move to be accepted. To do this,
    at each step, the Gillespie algorithm samples an exponential waiting time with rate $R(\sigma^{(j)})=\sum_iw(\sigma^{(j)}\to\sigma^{(i)})$, then selects the next configuration with probability $w(\sigma^{(j)}\to\sigma^{(i)})/R(\sigma^{(j)})$. Time is expressed in units of one attempted spin flip on average, so that one Monte Carlo sweep corresponds to $N$ time units.   
    The implementation is thoroughly described in App.~C of Ref.~\cite{margiotta:19}.
\end{description}
Ref.~\cite{li:26} also applies the first of the two ideas, by only storing the energies of explored configurations. This allows them to reach system sizes of $N=128$ for $10^9$ steps. Here we report simulations for $N\leq256$, and for $N=128$ we can simulate $10^{18}$ time steps. 
Our code is available and usable at \url{https://github.com/matthewcarbone/rem}.

\section{Numerical Results}\label{sec:results}
For both EREM and REM, we perform numerical simulations at inverse temperatures $\beta=1.33, 2, 4$. From Eqs.~\eqref{eq:crit-temp-REM} and~\eqref{eq:crit-temp-EREM}, the values of the inverse critical temperatures are $\beta^\mathrm{EREM}_\mathrm{c}=1$ and that of the REM is $\beta_\mathrm{c}\approx1.177$, so all simulations are in the low-temperature (high-$\beta$) phase.

In App.~\ref{app:sim}, Tab.~\ref{tab:simulations}, we show all the simulated parameters. Every run has different initial conditions, quenched energies $\{E_i\}$, and noises of the dynamics.
For all observables, we report the average over all runs. 
In the following, we focus on the observables one by one.

\subsection{Energy}

\subsubsection{Instant energy}
\begin{figure}[t]
    \centering
    \includegraphics[width=0.49\columnwidth]{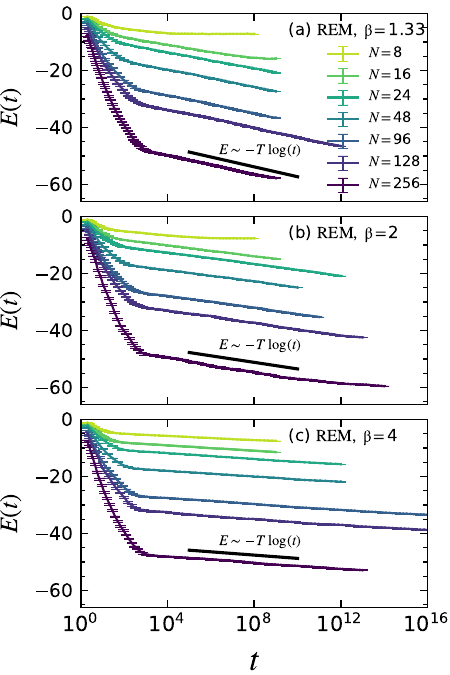}
    \includegraphics[width=0.49\columnwidth]{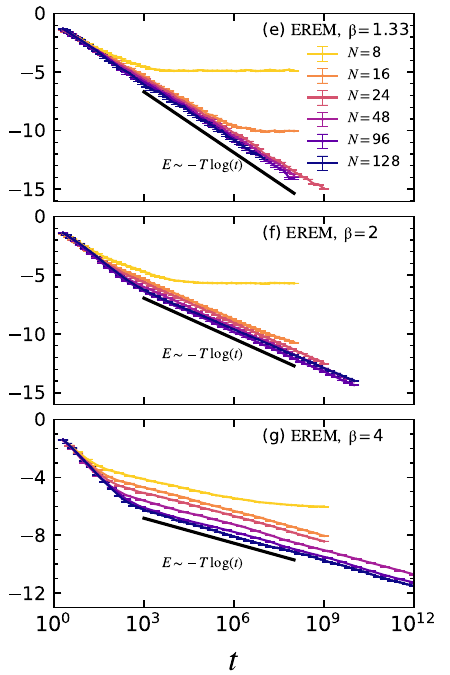}
    \caption{Energy $E(t)$ as a function of time $t$. 
    REM on the left side and EREM on the right. From top to bottom, the temperature $T=1/\beta$ decreases. Darker colors correspond to larger system sizes. The straight black segments indicate the scaling $E(t)\sim -T\log(t)$ [Eq.~\ref{eq:et-act}], which agrees with the long-time behavior of the systems with larger spin sizes. See Fig.~\ref{fig:energy_short} for short-time zooms and fits, and Fig.~\ref{fig:energy_intensive} for the intensive energy, $E(t)/N$. 
    }
    \label{fig:energy_figure}
\end{figure}

In Fig.~\ref{fig:energy_figure}, we show the average energy as a function of time, in the REM and EREM, for three different inverse temperatures, $\beta=1.33,2,4$, all in the low-temperature phase.
Except in the higher temperatures of the EREM, one can distinguish the transition from a diffusive regime at short times, to an activated regime at long times, where the energy follows Eq.~\eqref{eq:et-act}.

\subsubsection{Maximum energy, Threshold Energies and Ridge Energy}
\label{sec:emax}

\begin{figure}[t]
    \centering
    \includegraphics[width=0.98\columnwidth]{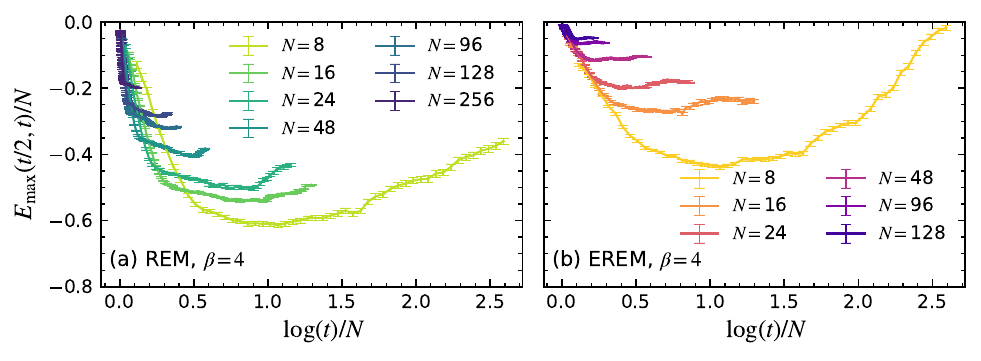}
    \includegraphics[width=0.98\columnwidth]{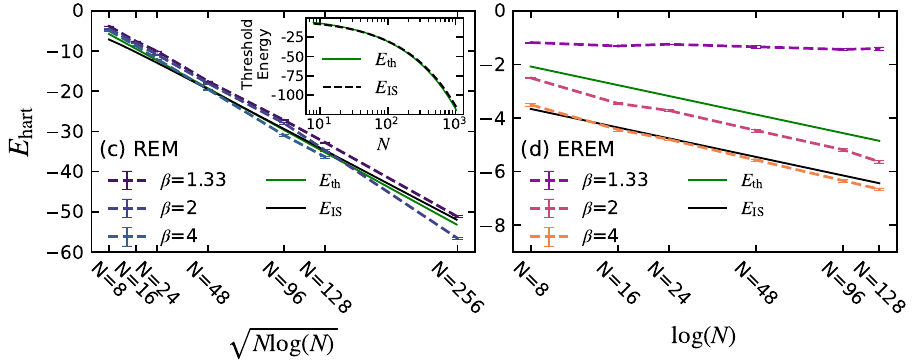}
    \caption{
    \textbf{Top}: $\Emaxtt/N$ as a function of $\log(t)/N$ (as Fig.~3 of Ref.~\cite{hartarsky:19}), at $\beta=4$ for the REM (left) and EREM (right). \\
    \textbf{Bottom}: $\Ehart$ [Eq.~\eqref{eq:E-hartarsky}] for the REM (left) and the EREM (right). The $x$ axes are scaled by the threshold energy, so that if $\Ehart$ correctly identifies the threshold energy, the curves should fall on a linear line. The dashed lines are $\Ehart$ measured using the minimum of $\Emaxtt/N$ in the top panels. Darker dashed lines correspond to higher temperatures ($T=1/\beta$). The green solid lines show the threshold energy from Eq.~\ref{eq:eth-GREM} and Eq.~\ref{eq:eth-EREM}. The black solid lines show the finite-size inherent-structure energy, as given by Eq.~\ref{eq:eth-corrected-GREM} and Eq.~\ref{eq:eth-corrected-EREM}. \textbf{Inset}: Threshold energy (green) and the finite-size inherent-structure energy (black) as a function of spin size for the REM, with a logarithmic $x$-axis. 
    }
    \label{fig:emax_figure_2}
\end{figure}

In Fig.~\ref{fig:emax_figure_2}--top we show $\Emaxtt/N$ as a function of $\log(t)/N$. 

The minimum becomes progressively flatter with increasing $N$. This is expected because the crossover is controlled by a subextensive energy scale. In the REM and EREM, respectively, $\frac{\Eth}{N}\sim-\sqrt{\frac{2\log N}{N}},\qquad\frac{\Eth}{N}\sim-\frac{\log N}{N}$, both of which vanish in the thermodynamic limit. Moreover, fluctuations between the lowest few neighboring energies are 
$\Delta^\mathrm{REM}\sim\mathcal{O}(\sqrt{N/\log N})$ 
in the REM and $\Delta^\mathrm{EREM}\sim\mathcal{O}(1)$ in the EREM~\cite{baityjesi:18}. Once divided by $N$, these differences vanish as $1/\sqrt{N\log N}$ and $1/N$. A range of windows that are microscopically distinct can therefore have indistinguishable intensive maxima. The flattening is further enhanced by the increasing separation between the rapid descent to the first local minimum and the rare activated excursions that create new maximum-energy records.


In Fig.~\ref{fig:emax_figure_2}--bottom, we show that $\Ehart$ 
extracted from this minimum follows the threshold scale when activation is energy driven.
In the EREM (Fig.~\ref{fig:emax_figure_2}--d) at $\beta=4$, $\Ehart$ is closer to the finite-size inherent-structure threshold $\Ethcorrected$ than to the one-neighbor quantile $\Eth$. This indicates that the decreasing branch of $\Emaxtt$ retains information about the depth reached during the initial downhill search. The agreement should therefore be interpreted as identifying the finite-size dynamical threshold sampled by the quench, rather than as an exact equality between two independently defined finite-$N$ quantities. At $\beta=2$, finite-size crossover effects are expected because this value lies at the boundary between entropy- and energy-driven activation. At $\beta=1.33$, the threshold construction fails because the dynamics continues to move upward after crossing $\Eth$; its maxima are then controlled by the scarcity of descending directions rather than by the minimum energy barrier.

These effects cannot be appreciated in the REM, because $\Eth^\mathrm{(REM)}\simeq\Ethcorrected^\mathrm{(REM)}$ (Fig.~\ref{fig:emax_figure_2}--c), and because there is no entropy-driven activated phase.

\subsubsection{Comparing different estimators of the threshold}
\begin{figure}[t]
    \centering
    \centering
    \includegraphics[width=0.98\columnwidth]{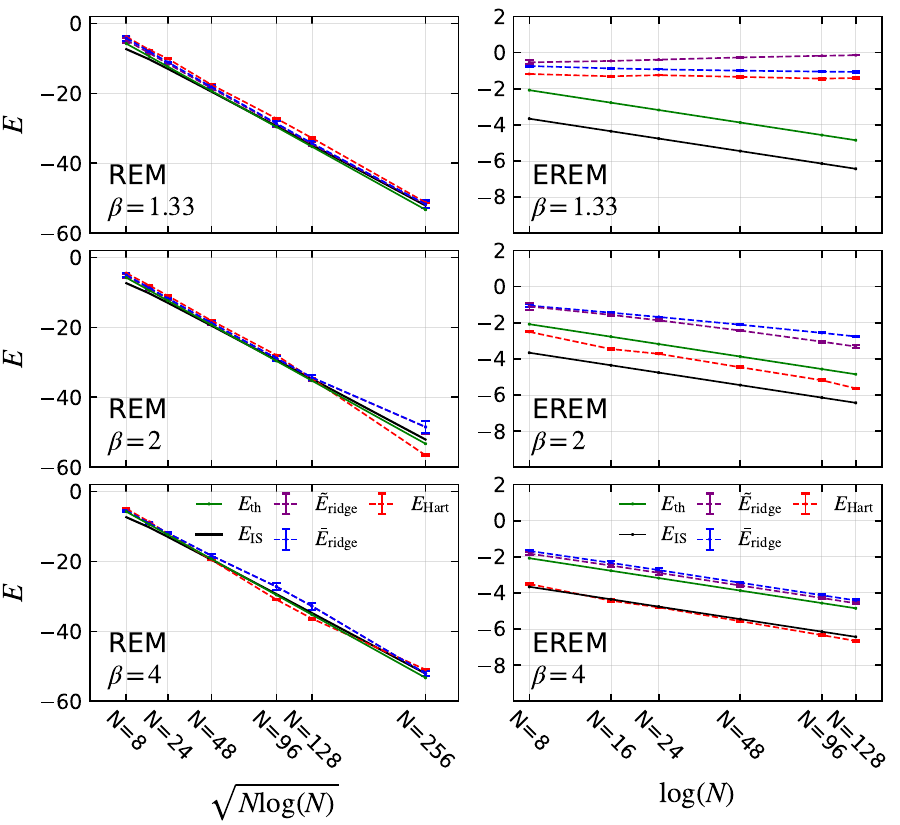}
    \caption{Estimators of the threshold energy for the REM (left) and EREM (right) with $\beta=1.33, 2, 4$ at various $N$ values. The $x$ axes are scaled by the threshold energy from Eq.~\ref{eq:eth-GREM} and Eq.~\ref{eq:eth-EREM}, so that if an estimator correctly identifies the threshold energy, the corresponding curve should fall on a straight line. The estimators are $\Eth$ (solid green), $\Ethcorrected$ (solid black), $\Ehart$(dashed red), the mean ridge energy $\bar{E}_{\rm ridge}$ (dashed purple) and the median ridge energy $\tilde{E}_{\rm ridge}$ (dashed blue). In the REM, all estimators agree within the resolution of the simulations and share the same leading scaling. In the EREM, the estimators identify significantly different energies, and their relation changes depending on the temperature.
    }
    \label{fig:allEnergy}
\end{figure}

We want to elucidate the relationship of several quantities that can be used to identify the threshold energy.
Fig.~\ref{fig:allEnergy} depicts two static energy scales, $\Eth$ and $\Ethcorrected$, and two dynamical quantities, $\Er$ and $\Ehart$. These should not be regarded as four equivalent estimators of a unique finite-size threshold. 
Since the latter two depend on the paths selected by the dynamics, they can distinguish between different activation mechanisms.

In the REM (Fig.~\ref{fig:allEnergy}--left), all four quantities have the same leading $-\sqrt{N\log N}$ scaling, and collapse onto each other. In particular, the dynamical measurements of the threshold are compatible with the static ones.
The diverging gap $\Delta^\mathrm{REM}$ between the lowest and the next-lowest neighboring levels strongly selects near-optimal exit paths, explaining why both dynamical measurements remain close to the static threshold scale. This is also consistent with the absence of an asymptotically entropy-driven phase in the Gaussian REM.

The EREM (Fig.~\ref{fig:allEnergy}--right) makes the distinction between the observables visible. In the energy-driven regime ($\beta=4$), $\Er$ follows $\Eth$, because an actual transition out of a basin must cross the boundary at which descending neighbors become available. By contrast, $\Ehart$ is closer to $\Ethcorrected$, because its minimum occurs after the initial downhill selection of a basin but before activated upward records become common. In the entropy-driven regime ($\beta=1.33$), the system is pushed above $\Eth$ toward the attractor energy $\Ea$. Both dynamical quantities can then overshoot the static threshold: rather than estimating $\Eth$, they diagnose that barrier height is no longer the dominant control on the dynamics. Since $\beta_\mathrm{a}=2$, the behavior at $\beta=2$ can be interpreted as a finite-size crossover between these two limiting mechanisms.

Strictly speaking, $\Er$ is not “the minimum energy necessary to escape a trap.” It is the highest energy actually visited along a sampled transition. It is therefore an upper bound on the minimum required barrier and can depend on path selection, recurrence, and the definition of a basin. Its agreement with $\Eth$ in the energy-driven regime indicates that the dynamics selects nearly minimal exits; it does not make the two definitions identical.

The comparison with Ref.~\cite{carbone:22} also requires some care. There, while $\Er$ and $\Eth$ scale in the same way, the two quantities are separated by a gap, which we do not observe in some of our runs (\textit{e.g.} REM for $\beta=4$).
That work reported the median ridge energy and used memory-1 dynamics (\textit{i.e.} the energy of all previously seen configurations except the last is lost) for $N>24$, whereas the present simulations retain the full energy history. 
For this reason we report both the mean and the median $\Er$. Since they do not differ sizably, this suggests that reducing the memory in the dynamics changes energy-driven transition paths. 
We also note that, in the entropy-driven regime (EREM, $\beta=1.33$), average and median $\Er$ separate.

\paragraph*{An argument on the difference between EREM and REM.}
A main difference between the EREM and the REM is the way the differences between energies scale. In the REM, the typical energy difference between the lowest and the  second-lowest energy neighbors is of order $\Delta^\mathrm{REM}\sim\sqrt{N/\log{N}}$, meaning that there is a diverging penalty between hopping to another minimum through the lowest-energy and the second-lowest energy configuration. In the EREM, the energy differences are of order one~\cite{baityjesi:18}, so different paths are similarly likely. This means that hopping along alternative paths is disfavored in the REM, and more common in the EREM. It also makes the dynamics of the REM more constrained to a low number of configurations with respect to the EREM. This can also be seen in Fig.~\ref{fig:CacheUsage} (App.~\ref{app:cache}), which indicates how many configurations were seen by the system as a function of $t$: this number grows faster in the EREM than in the REM.

\subsection{Time scales}
\begin{figure}[t]
    \centering
    \includegraphics[width=.95\columnwidth]{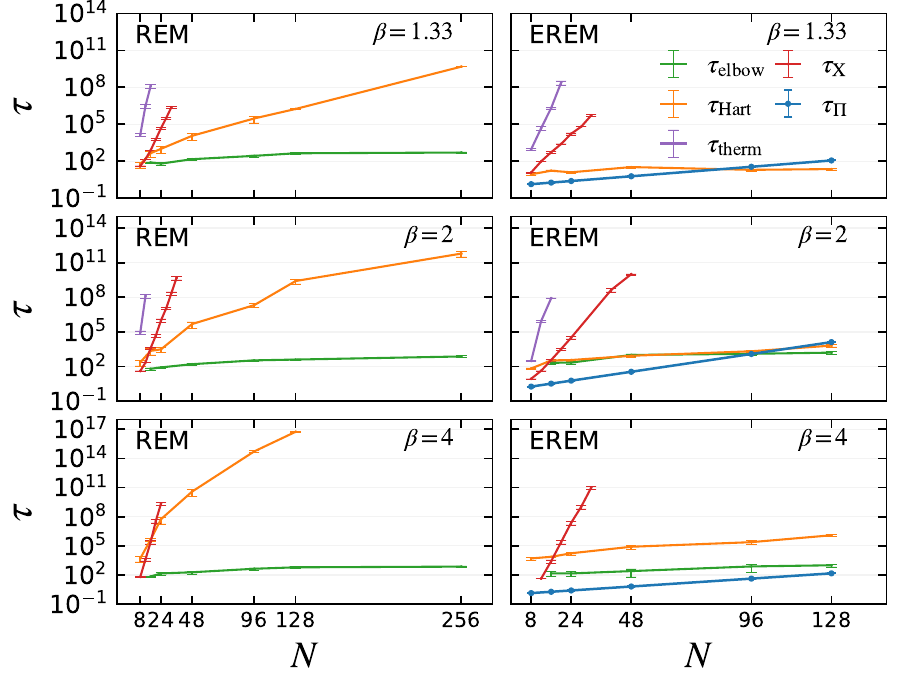}
    \caption{The time scales $\thart$, $\ttherm$, $\tx$ (with $X=-0.6$ in the REM and -0.3 in the EREM), $\telbow$ and $\tPi$ [Eq.~\ref{eq:tpi}]. The $x$ axis is on a linear scale. Zooms for $\telbow$ and $\thart$ are displayed in Fig.~\ref{fig:elbowtime}.
    The time $\telbow$ could not be calculated in the EREM at $\beta=1.33$, because the elbow in $E(t)$ was too slight (see Fig.~\ref{fig:energy_figure}); $\tPi$ could only be calculated in the EREM; $\ttherm$ is reached only at higher temperatures and for smaller spin size systems.
    }
    \label{fig:timescales}
\end{figure}

In Fig.~\ref{fig:timescales}, we show the time scales that we measured in our runs: $\thart$, $\ttherm$, $t(E_{-0.3/-0.6})$, $\telbow$, $\tPi$. We highlight that while most of our runs are not long enough to reach thermalization (we are interested in what happens before thermalization is reached),
they all surpass by several orders of magnitude all the time scales that are typically used to indicate that the system is in the activated dynamics regime (Fig.~\ref{fig:timescales}).

\begin{figure}[t]
    \centering
    \includegraphics[width=0.98\columnwidth]{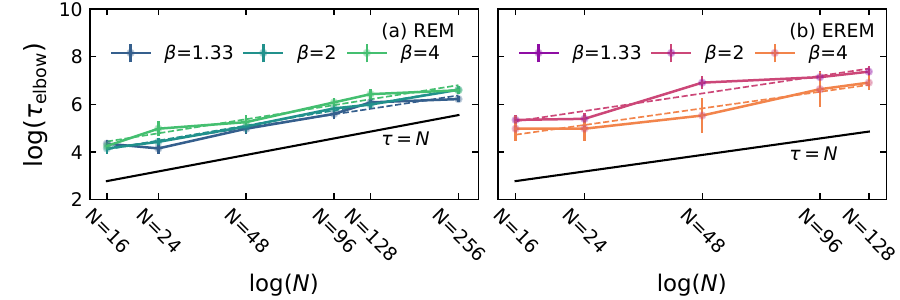}
    \includegraphics[width=0.98\columnwidth]{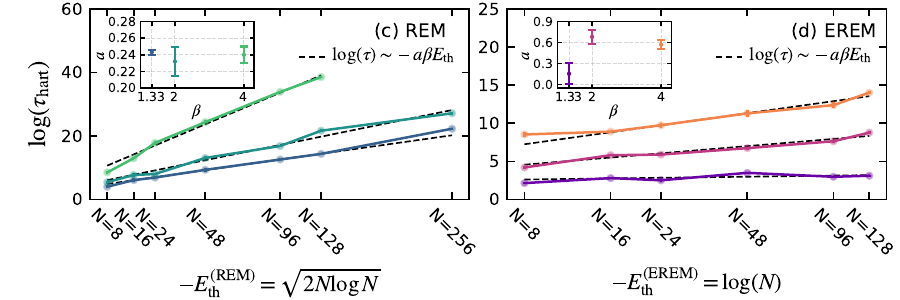}
    \caption{\textbf{Top}: $\telbow(N)$ on a logarithmic scale at $\beta=1.33, 2, 4$ in the REM (left) and at $\beta=2, 4$ in the EREM (right). Lighter colors represent lower temperatures, with $T=1/\beta$. Colored dashed lines show linear fits to $\log(\tau_{\rm elbow})$ versus $\log(N)$. The corresponding slopes, from high to low temperatures, are $0.9 \pm 0.1$, $0.93 \pm 0.03$, and $0.85 \pm 0.09$ for the REM, and $1.1 \pm 0.2$ and $1.0 \pm 0.1$ for the EREM. The black reference line indicates linear scaling, $\tau_{\rm elbow}=N$.\\
    \textbf{Bottom}: $\log(\thart)$ as a function of $-E_{\rm th}$, given in eq.~\eqref{eq:eth-EREM} and eq.~\eqref{eq:eth-GREM}. The dashed lines represent linear fits of the form $\log(\tau_{\rm Hart})=-a\beta E_{\rm th}+b$. The slopes of the linear fits at $\beta=1.33$, $2$, and $4$ are indicated in the insets of panels (c) and (d). 
    In the REM, the temperature-normalized slope coefficient $a$ is independent of $\beta$, yielding $\tau_{\rm Hart}\sim\exp(-a\beta E_{\rm th}^{\rm (REM)})$. 
    In the EREM, $a$ varies at $\beta \ge 2$ and $\beta < 2$. The values of $a$ are listed in Table~\ref{tab:tau_hart_fitting_parameter}.
    }\label{fig:elbowtime}
\end{figure}

These out-of-equilibrium time scales diverge at different rates, with $\ttherm$ and $t(E_{-0.3/-0.6})$ growing exponentially with $N$ (Fig.~\ref{fig:timescales}), and $\thart$ and $\telbow$ growing slower but still diverging (Figs.~\ref{fig:timescales} and~\ref{fig:elbowtime}). The time $\telbow$ is linear in the system size (Fig.~\ref{fig:elbowtime}a,b), since it takes order $N$ steps to reach a local minimum~\cite{hartarsky:19}. The growth of $\thart$ depends on the temperature and is proportional to the threshold energy: $\thart\sim\exp(-a\beta\Eth)$, where $a$ is a model-dependent constant. Since $\Eth$ is not extensive in $N$, $\thart$ grows subexponentially. Notice also (Fig.~\ref{fig:elbowtime}c,d) that,
while, in the REM, $a$ is the same for all simulated temperatures, in the EREM it seems to depend on whether the system is in the entropy- ($\beta=1.33$) or in the energy-driven activated dynamics regime ($\beta=2,4$).

\begin{table}[h]
    \centering
    \begin{tabular}{c|c|c||c|c|c}
        Model & $\beta$ & $a$ & Model & $\beta$ & $a$\\ \hline\hline
        REM & 1.33 &  0.243 $\pm$ 0.003 & EREM & 1.33  &  0.16 $\pm$ 0.15 \\
        REM & 2    &  0.23  $\pm$ 0.02  & EREM & 2     &  0.68  $\pm$ 0.09  \\
        REM & 4    &  0.24  $\pm$ 0.01  & EREM & 4     &  0.57  $\pm$ 0.06  \\
    \end{tabular}
    \caption{ The parameters of the linear fitting of $\thart$ corresponding to  $\thart \sim \exp(-a \beta \Eth)$. The parameter $a$ agrees within the uncertainties at all $\beta$s for the REM, while $a$ is different for the EREM between $\beta \ge 2$ and $\beta <2$.
    }
    \label{tab:tau_hart_fitting_parameter}
\end{table}

Finally, for the EREM, we also show the characteristic time extracted from the aging functions, $\tPi$. This quantity is exponential by definition [Eq.~\eqref{eq:tpi}], and grows more slowly than the other measured exponential time scales, $\ttherm$ and $\tx$.

\subsection{Aging functions}

\subsubsection{Comparing different aging functions in the EREM}
\begin{figure*}[t]
    \centering    \includegraphics[width=0.98\textwidth]{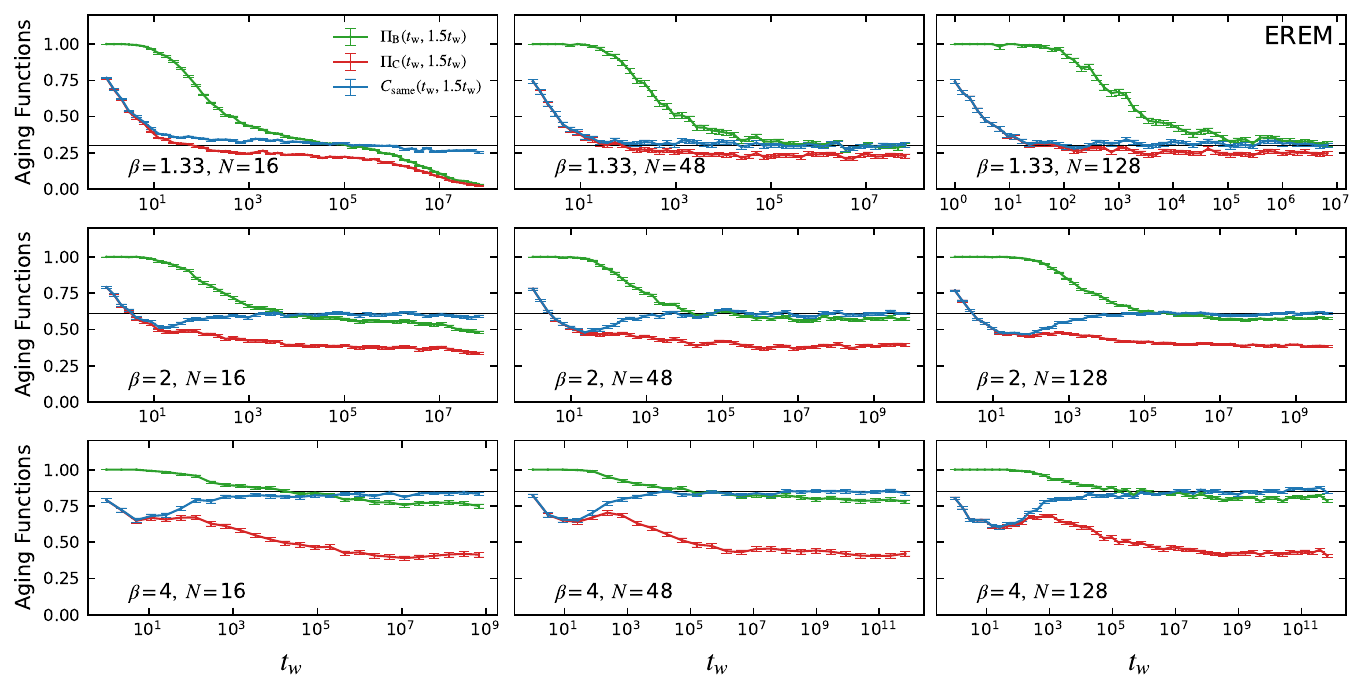}
    \caption{Comparison of the three aging functions, $\PiBasin(\tw,1.5\tw)$ (green), $\PiConf(\tw,1.5\tw)$ (red) and $\PiConfCoarse(\tw,1.5\tw)$ (blue), for the EREM at different $\beta$ with different $N$. Each row corresponds to the same temperature, while each column corresponds to the same system size. The horizontal line is the limit of the aging function predicted by the arcsine law [Eq.~\ref{eq:arcsin}]. $\PiConf(\tw,1.5\tw)$ does not converge to this limit for large $\tw$. $\PiConfCoarse(\tw,1.5\tw)$ converges quicker than $\PiBasin(\tw,1.5\tw)$, and its asymptotic value is closer to the arcsine law value. 
    }
    \label{fig:agingcompareEREM}
\end{figure*}

We now turn to the aging functions. In Fig.~\ref{fig:agingcompareEREM}, we show, in the EREM, the three aging functions defined in Sec.~\ref{sec:obs}. As already shown in Ref.~\cite{baityjesi:18}, $\PiConf$ does not converge to the arcsine law limit, meaning that single configurations cannot be considered as equivalents of traps in the TM. Based on this observation, the coarsened aging function $\PiBasin$ was proposed~\cite{baityjesi:18}, where all the configurations visited while remaining below $\Eth$ are considered as belonging to the same trap. From Fig.~\ref{fig:agingcompareEREM}, we see that this function converges well to the arcsine law, with small deviations at lower temperatures, that in Ref.~\cite{baityjesi:18} were considered finite-size effects.
Our simulations show that these deviations persist even for larger system sizes. Our explanation of this is based on the observation that the (E)REM dynamics is non-renewal because recently visited basins have a higher probability of being visited~\cite{baityjesi:18}. Therefore, if a basin is left and shortly after revisited, this should be considered as if the basin was never left. While $\PiBasin$ coarsens intra-basin movements into a single trap, it does not coarsen returns to the same basin. $\PiConfCoarse$, instead, coarsens extra-basin returns too. It should therefore should be the right observable, and it is indeed the quantity used in Ref.~\cite{gayrard:19b}. In fact, we see that $\PiConfCoarse$ does not have the small low-temperature deviations that we observed with $\PiBasin$. Additionally, $\PiConfCoarse$ converges faster than $\PiBasin$ and does not depend on a parameter ($\PiBasin$ depends on a threshold defining when a basin is left).

Finally, we note that the long-time agreement of $\PiConfCoarse(\tw,1.5\tw)$ with the arcsine law does not appear influenced by whether the dynamics takes place in the entropy- ($\beta<2$) or energy-driven ($\beta>2$) activated regime, indicating that the TM predictions can be verified with different underlying dynamical regimes (entropy- and energy-driven activation).
In App.~\ref{app:aging}, we show the three aging functions for EREM and REM, for all system sizes and temperatures.

\subsubsection{TM-likeness of the EREM}
Numerical verification that the EREM has TM-like dynamics was obtained in Ref.~\cite{baityjesi:18}, and we now refined it by using $\PiConfCoarse$ -- instead of $\PiBasin$ --, which converges better and faster to the arcsine law (Fig.~\ref{fig:agingcompareEREM}).

\subsubsection{TM-likeness of the REM}
\paragraph{TM predictions not fulfilled.}
In the case of the REM, two predictions of the TM, $E(t)$ and $\psi(\tau)$, were observed in Ref.~\cite{baityjesi:18}, but two hallmark evidences of TM-likeness are missing: the aging function behavior and renewal dynamics.
This is not by chance, since with Gaussian energy distributions there is no single diverging time scale and even in the Gaussian TM it is challenging to verify TM-likeness numerically~\cite{cammarota:18}.
In the Gaussian TM, the aging functions do not plateau to an asymptotic value, and the limiting values of the aging functions are related to a specific exponential time scale [Eq.~\eqref{eq:arcsin-GTM}]. There, TM-likeness implies that there is a time scale 
\begin{equation}\label{eq:tpi}
\tPi\sim\exp(\gamma N)\,,
\end{equation}
regulating the decay of the aging functions. This time scale is regulated by $\gamma=\sqrt{\varepsilon}\bcREM\beta=\beta^2 x$, where $\varepsilon$ indicates how much of the phase space has been visited, indicating that one should observe a convergence to the arcsine law with a modified exponent $x'=\tfrac{\sqrt{\varepsilon}\bcREM}\beta$~\cite{cammarota:18}.

As a consequence, one can elicit TM-like aging functions by rescaling them by a factor $\exp(\gamma N)$ and checking whether functions for different $N$ intersect at the same time, $\tPi$. From $\tPi$ we can obtain $\gamma=\log(\tPi)/N$, from which we can extract 
\begin{equation}\label{eq:rho}
\varepsilon=\left(\frac{\gamma}{\bcREM\beta}\right)^2\,.    
\end{equation}
This value of $\varepsilon$ can be used to extract $x'$, which can be used as an effective reduced temperature in the arcsine function, $H_{x'}(\omega)$~\cite{cammarota:18}. This provides us with a quantitative relationship predicted by the TM, between the crossing time scale and its height.
This procedure can be performed in a reversed order, by starting from the crossing height $H^*$, instead of the crossing time $\tPi$.

\begin{figure}[t]
    \centering
    \includegraphics[width=0.49\columnwidth]{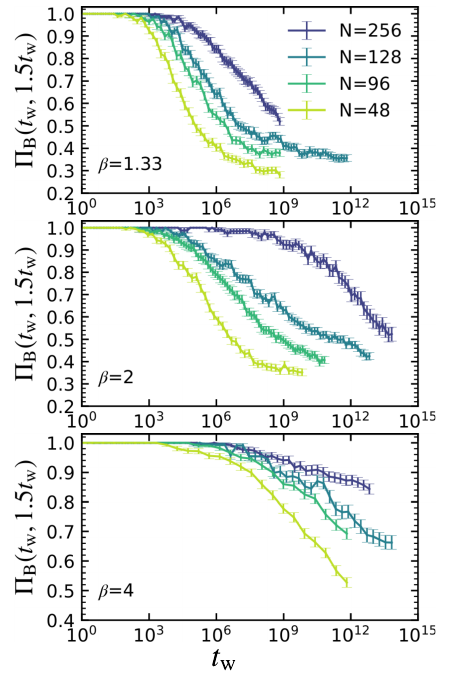}
    \includegraphics[width=0.395\columnwidth]{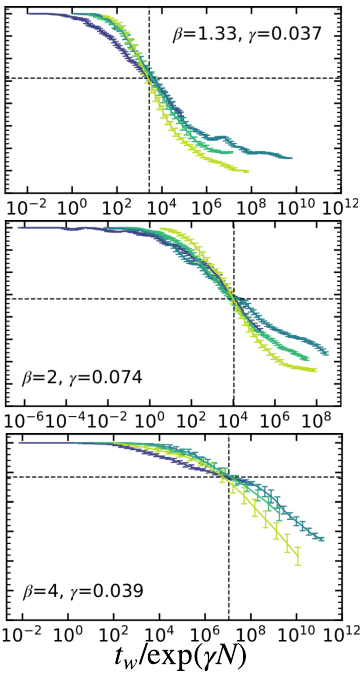}
    \caption{Basin aging functions, $\PiBasin(\tw,1.5\tw)$, in the REM. 
    \textbf{Left}: As a function of $\tw$. 
    \textbf{Right}: As a function of $\tw/e^{\gamma N}$. The vertical dashed line identifies $\tPi$, the horizontal one identifies $H^*$. For visualization purposes, curves in the right column are smoothed by averaging five consecutive data points (the point itself, the two preceding points, and the two following points). 
    The values of $\gamma$ and $H^*$ in Table II are thus approximate visual estimates; error bars are calculated using the Jackknife method~\cite{baityjesi:16}.
    }
    \label{fig:agingrescaleGREM}
\end{figure}

In Fig.~\ref{fig:agingrescaleGREM}--left, we show $\PiBasin$ in the REM. In Fig.~\ref{fig:agingrescaleGREM}--right we show that the data is compatible with crossings at an exponential time scale.\footnote{Note that $N\leq48$ was required to obtain the crossings, so these crossings could not be found in previous numerical work~\cite{baityjesi:18}.} In Tab.~\ref{tab:crossings}, we show measured crossing time scales $\gamma$ and heights $H^*$. We also show quantities that are derived from $\gamma$ and heights $H^*$, following equalities that would imply a trap-like dynamics. In a TM-like regime, we would expect the measured plateau height to correspond to the one that corresponds to an arcsine law with reduced temperature $x(\gamma)$, $H_{x(\gamma)}(\omega)$; and we would expect the reduced temperature $x(\gamma)$ derived from $\gamma$, to be the same as if we calculated it from $H^*$.
Instead, the measured and predicted crossing heights differ consistently, so these crossings are not an indication of TM-like behavior. 
The observed basin-persistence crossings are pre-asymptotic and fail the quantitative Gaussian-TM relation. They therefore do not constitute a numerical verification of trap-like aging. This does not contradict the rigorous asymptotic trap-like result for the REM, because the observable, scale, and limiting regime are different.\\
\begin{table}[t]
    \centering
    \begin{tabular}{c|cc|ccc|cc}
        $\beta$ &  
        $\gamma$ & $H^*$ & 
        $\varepsilon$ & $x(\gamma)$  &$H_{x(\gamma)}(\omega)$& $x'(H^*)$ & $\gamma(H^*)$ \\\hline\hline
        1.33  &  0.037 &0.73 & $6\times10^{-4}$ & 0.0209  & 0.991& 0.385 & 0.68\\
        2     &  0.074 &0.69 & $1\times10^{-3}$ & 0.0185  & 0.992& 0.425 & 1.70 \\
        4     &  0.039 &0.88 & $7\times10^{-5}$ & 0.0024  & 0.999& 0.212 & 3.39
    \end{tabular}
    \caption{Crossings of $\PiBasin(\tw,\tw(1+\omega))$, with $\omega=1/2$ (from Fig.~\ref{fig:agingrescaleGREM}). 
    The scaling factor $\gamma$ is such that the curves in Fig.~\ref{fig:agingrescaleGREM} cross at a time $\exp(\gamma N)$. 
    $H^*$ is the measured crossing height.
    The quantity $\varepsilon$ is computed from the measured $\gamma$ through Eq.~\eqref{eq:rho}.
    The effective reduced temperature is calculated both from $\gamma$, as $x(\gamma)=\tfrac{\gamma}{\beta^2}$, and from $H^*$, as $x': H_{x'}(\omega)=H^*$.
    $H_{x(\gamma)}(\omega)$ is the crossing height expected from the crossing time scale. The last column is the scale exponent associated with $H^*$ under the TM relation, $\gamma(H^*)=x(H^*)\beta^2$.
    }
    \label{tab:crossings}
\end{table}



\paragraph{Returns to previously visited configurations}
We can reach similar conclusions by observing $\PiConfCoarse$ (Fig.~\ref{fig:aging_confcoarse}, App.~\ref{app:aging}), which plateaus at high values and in most cases does not descend within our simulation times (and thus exhibits no crossings).
We know that $\PiConfCoarse$ should cross or converge at an \textit{exponential} time scale~\cite{gayrard:19b,cammarota:18}. This time scale seems to be much larger than the simulated times, since $\PiConfCoarse$ is essentially flat for most simulated $N$ and $\beta$, and crossings on the available data are only possible at small (linear) time scales. Therefore, since the probability of being in the same configuration at times $\tw$ and $1.5\tw$ is larger than what predicted from a TM, the system is likely returning to previously visited configurations without fully decorrelating. This is confirmed by the observation that $\PiConfCoarse\geq\PiConf$ (since $\PiConfCoarse-\PiConf$ is the probability of coming back to the same configuration while abandoning it at least once), as seen in Fig.~\ref{fig:agingcompareGREM}.

At the largest waiting times investigated, the configuration persistence is approximately $p=50\%$, whereas the probability of occupying the same configuration at both observation times remains close to unity. Their difference implies that approximately $1-p=50\%$ of trajectories leave their configuration during the observation interval but return to it by the final observation. Thus, despite frequent departures, returns suppress configurational decorrelation on this time scale. This behavior is consistent with prolonged confinement within an effective trapping region, although these observables alone do not determine the number of distinct effective traps visited.
Gayrard describes the escape from a trap as the escape from a collection of basins, so this suggests that the simulations are still taking place on a time scale where the dominant mechanism is not the hopping from one trap to another.\\

\paragraph{Immediate Returns.}
While $\PiBasin$ represents permanence in a single basin until the first time it is abandoned, $\PiConfCoarse$ coarsens together all the repeated visits of a basin.
In Ref.~\cite{baityjesi:18}, it is argued that time scale corrections introduced by immediately and repeatedly returning to the same basin are at least of order $\tau_\mathrm{IR}\sim\exp(\beta\sqrt{N/\log(N)})$. For $\beta=4$, $N=128$, this is a subleading correction to scaling which slows down convergence by a factor $\approx10^9$. 
Since $\tau_\mathrm{IR}$ is the time scale for immediate returns, but returns to the same basin can also happen after visiting several configurations and traps, the relevant time scale corrections can be larger than $\tau_\mathrm{IR}$. 
This can explain why the time scale for observing renewal behavior in the REM is out of reach despite using Gillespie updates, and even though all other off-equilibrium time scales measured in our simulations are reached.

Finally, we look into $\PiConf$, which also does not display crossings (App.~\ref{app:aging}).
Since $\PiConf\leq\PiBasin$ (and the same is valid for the related characteristic times), we can conclude that single configurations are not suitable candidates for traps, while basin-coarsened collections of configurations could. This was also stated in Ref.~\cite{baityjesi:18}.\\

\paragraph{Finite time vs finite size.}
Ref.~\cite{gayrard:19b} includes a large finite-\(N\) correction to the leading \(e^{\gamma N}\) scale. The corrected time scale for TM-like dynamics is
\begin{equation}\label{eq:gayrard-corrections}
    \log \cN=\gamma N-\frac{1}{2x}
\left[\log\!\left(\frac{\beta_c^2\varepsilon N}{2}\right)+\log(4\pi)+o(1)\right].
\end{equation}
On one side, this correction is telling us that a single exponential time scale will dominate for large-enough $N$. On the other side, it is also includes the simulation time, through the effective reduced temperature $x$, which multiplies the subleading corrections to scaling, so large system sizes might not be enough, if not coupled to long-enough simulation times (where long-enough is an exponential time scale that we cannot estimate beforehand).
In fact, the $x$ values that we report in Tab.~\ref{tab:crossings} are small (meaning that the simulations were not long enough), so finite-size corrections are amplified.

\paragraph{Why $\PiConfCoarse$ converges faster in the EREM and slower in the REM.}
We saw that $\PiConfCoarse$ converges faster than $\PiBasin$ in the EREM, but slower in the REM. We argue that this is because of inherently different dynamics occurring in EREM and REM.
In the EREM, the energy difference between two configurations around the threshold is of order 1, whereas it diverges with $N$ in the REM. This means that, when escaping a basin, a large number of directions can be chosen, and it is entropically unfavorable to come back to a previously visited basin. In the REM, the path followed by the system is highly constrained by the barriers, so it is low-dimensional and returns are easier. This is confirmed by observations in Ref.~\cite{baityjesi:18}, showing that dynamics are less renewal in the REM than in the EREM, and that transitions between basins require a constant number of steps in the REM, while in the EREM it grows with $N$~\cite{baityjesi:18}.
Finally, since the equivalent of a trap is not a basin, but most likely a collection of basins, and since this is dominated by the time scale relative to the deepest basin, we highlight that one should not think of REM basins as the equivalent of a TM trap. Instead, a trap is a multi-basin structure, which is best identified through the deepest of those basins. Therefore, renewal dynamics can only be recovered when a large-enough patch of phase space has been visited, so that entropic effects make it hard to return to this basin.

\section{Conclusion \& Discussion}

\subsection{Summary}
We studied numerically the Random Energy Model, with an exponential (EREM) and a Gaussian (REM) energy distribution. Since previous work suggested that asymptotic behaviors are not visible because of finite-size effects~\cite{baityjesi:18,hartarsky:19}, we developed a new algorithm, based on Gillespie and stacking, which allowed us to increase the accessible sizes by a factor 10.\footnote{The code is available at \url{https://github.com/matthewcarbone/hdspin}} The relevant time scales also increase, so we measured a set of time scales extracted from the energy, which ensured that our simulations were deep in the activated dynamics regime.
Our simulations allowed us to analyze a previously proposed method to measure the threshold energy through dynamical measurements, by monitoring the maximum energy reached in the time interval $[t/2,t]$~\cite{hartarsky:19}. We found that this method indeed yields the threshold energy, but only when the activated dynamics is energy-barrier-driven ($\beta>2$). When the activated dynamics is entropy-driven (such as in the EREM for $1<\beta<2$), the method does not yield the threshold energy, indicating that it can be used to identify the kind of activation governing the dynamics. We also compared this method with other methods for calculating the threshold energy, and showed that finite-size corrections to the threshold energy are needed if one interprets the threshold energy as the energy that one finds when following a quench from a random configuration.

We then analyzed the aging functions. In the EREM, we obtain faster and more precise convergence to the arcsine law -- \textit{i.e.} the limit predicted by the TM --, if we use the function $\PiConfCoarse$ (the probability of being in the same configuration at two times), instead of the previously used $\PiBasin$ (probability of not leaving a basin)~\cite{baityjesi:18}. $\PiConfCoarse$ is also the right observable if one aims at showing trap-like behavior in the REM~\cite{gayrard:19}. The long-time 
agreement with the temperature-dependent arcsine prediction is observed on both sides of the crossover from entropy- to the energy-driven activation.\\
In the REM, we would expect that the aging functions cross at exponential time scales if the dynamics are TM-like.
For large-enough sizes, $\PiBasin$ exhibits crossings, but we show that those are not stemming from TM-like behavior. We provide evidence that for observing TM-like predictions, times much longer than the time scales estimated through the energy are needed, which are far beyond numerical reach.

\subsection{Out of equilibrium dynamics gives rise to several independent time scales} 
Our study shows that reaching activated dynamics does not guarantee that TM aging is observable.
We observed several different time scales. Some scale with $N$, some as $e^{\beta N}$, others with an inbetween scaling (\textit{e.g.} $e^{\beta\sqrt{N/\log N}}$).
This was also observed in 3D glassy systems~\cite{janus:23b}, where different length scales (thus, time scales) grow separately while the system is out of equilibrium.
Each process dominates in a separate moment (\textit{e.g.} diffusion to a local basin, exit from basin, immediate return in a basin, renewal dynamics), and it might be irrelevant to look at the leading time scales --such as that for the appearing of TM-like aging--, if those will never be reached during any observation time. It might instead make more sense to have a correct estimate of the time scale of each process, focus on those processes that occur on time scales which are experimentally relevant, and treat larger times as infinite.

\subsection{Hartarsky Method}
As we verified, the Hartarsky method for the identification of the threshold energy, indeed provides an accurate estimate of the threshold energy, but only provided that the activated dynamics is energy-driven. Aside from being used as a method to identify the threshold in systems with energy-driven activation, this method can also be used in systems, such as the $p$-spin model, where the threshold energy is known, but the dynamical mechanisms are not fully clear~\cite{stariolo:19,stariolo:20,franz:20,rizzo:21,ros:23b}. In this case, we conjecture that one can check in which regimes activation is entropy- \textit{vs} energy-driven, by measuring when the Hartarsky method leads to the analytical threshold energy.

\subsection{Choice of correlation functions}
Our work is an example of how similar reasonable choices of the aging functions can lead to very different results and interpretationss. 

First, $\PiConf(\tw,1.5\tw)$ quickly decays to zero, and reveals a behavior that cannot be reconnected to the TM.
Second, $\PiBasin(\tw,1.5\tw)$ also decays to zero, and shows a behavior which is qualitatively similar to what one expects from a TM-like system. However, its convergence to the arcsine law quantitatively fails at low temperatures in the EREM, and the exponential time scales it identifies in the REM are not consistent with TM-like dynamics. 
Finally, $\PiConfCoarse(\tw,1.5\tw)$ shows clear TM-like behavior in the EREM, while in the REM it stays close to 1, suggesting that longer simulation times are needed.

These differences partly explain discrepancies between the rigorous solution of the REM, showing that $\PiConfCoarse$ converges to the arcsine law function~\cite{gayrard:16,gayrard:19b}, with numerical work until now~\cite{cammarota:18,baityjesi:18,li:26}, which instead only analyzed $\PiConf$ and $\PiBasin$.

\subsection{Meaning of the threshold energy and its relation to traps}
In the $p$-spin model, the threshold energy can be defined as the highest energy at which an extensive number of minima is present, $e_\mathrm{th}$, but also as the typical energy at which quenches from high temperatures converge, $e_\mathrm{dyn}$. Since in the pure spherical $p$-spin model these two coincide~\cite{cugliandolo:93}, there is a risk of conflating the two concepts. In the mixed $p$-spin model, for example, $e_\mathrm{dyn}\neq e_\mathrm{th}$~\cite{folena:20, folena:20b}.

As we saw, also in the (E)REM, these definitions can differ. The energy needed to escape a minimum, $\Eth$, and the typical energy at which high-$T$ quenches converge, $\Ethcorrected$, differ by a subleading term which is comparatively large at the available system sizes. Depending on the kind of activation which dominates the model dynamics, we also saw that dynamical methods used to identify the threshold energy can converge to $\Eth$, to $\Ethcorrected$, or to neither.

There are further issues with the definedness of the threshold energy. These definitions, in fact, are inspired from an understanding of the $p$-spin model, but do not necessarily reflect their meaning in the TM.

In the TM, the threshold energy the energy needed to exit a trap. Once it is reached, the model loses memory of its past and its state is renewed.
In the REM, we have shown that a trap is not what we had previously defined as a basin, \textit{i.e.} a set of configurations connected below $\Eth$. In fact, when a basin is left, the system still has not lost memory of its past, while when a trap is left, it has. As we have seen in the REM, in simulations as long as $10^{18}$ steps, which visit large numbers of basins (Tab.~\ref{tab:simulations}), the renewal property is yet not recovered within the total simulation time scale. Since it is unclear when and whether traps are abandoned, the energy required to abandon the trap cannot be easily estimated. Therefore, the current evidence does not support that quantities such as $\Eth$ or $\Ethcorrected$ be seen as threshold energies in a TM sense. One exception could be when the dynamics are entropy-driven, as explained in the following section.

\subsection{Two routes to TM-like dynamics}

\begin{figure}
    \centering
    \includegraphics[width=0.95\columnwidth]{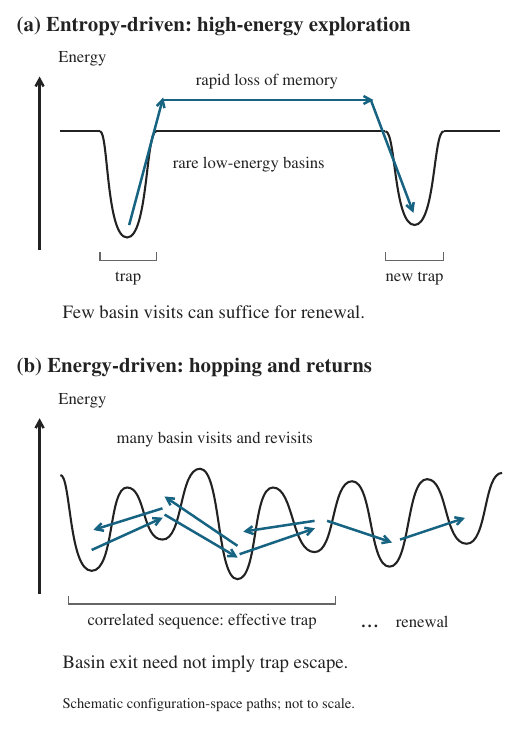}
    \caption{Two schematic routes to TM-like dynamics. \textbf{(a):} In the entropy-driven regime, exploration at high energy can erase  memory between visits to rare low-energy basins, as in the golf-course picture of Ref.~\cite{junier:04}. Few basin visits may then suffice for renewal. \textbf{(b):} In the energy-driven regime, activated hops and repeated returns can preserve memory across many basin visits; a basin exit need not be an effective trap escape. The horizontal square bracket denotes a correlated sequence, not a basin connected below a specified energy threshold. Lines sketch energy landscapes; arrows indicate transitions and their direction, not resolved energy trajectories. Horizontal positions do not represent physical distances, and the number of basins is illustrative.}
    \label{fig:two_routes_to_trap_dynamics}
\end{figure}

TM-like behavior need not arise from a unique microscopic mechanism.
Our results suggest that it can emerge in both the entropy-driven and
energy-driven regimes, although the way in which memory is lost differs.
The distinction is illustrated in Fig.~\ref{fig:two_routes_to_trap_dynamics}.

In the entropy-driven regime, high-energy excursions allow the system to
explore configuration space and decorrelate before finding another rare,
low-energy basin. Few basin visits, even a single one, may therefore suffice to
reach a new effective trap. This is suggested by the observation that the EREM aging functions $\PiBasin$ and $\PiConfCoarse$ have the same long-time limit at $\beta=1.33$.
This resembles the golf-course picture of
Ref.~\cite{junier:04}: long residence in a hole is followed by exploration
that erases memory before the next trapping event.

In the energy-driven regime, motion instead proceeds through activated
hops between low-lying basins, with repeated returns (so $\PiBasin$ and $\PiConfCoarse$ now have two different limits). Leaving a basin does
not then imply leaving an effective trap: many basin visits and revisits
may precede renewal. Thus, the relevant distinction is how renewal is reached.

\subsection{Comparison with Li \textit{et al.}}

Li \textit{et al.}~\cite{li:26} motivate a generalization of the TM, which introduces some finite-size corrections to the barrier distributions, by the disagreement between REM simulations and standard TM aging predictions. Our results confirm that substantial discrepancies persist over accessible simulation times. We differ, however, in the interpretation of what these discrepancies imply for the asymptotic dynamics of the REM.

For the Gaussian REM, trap-like aging does not require convergence to the fixed plateau obtained by applying the exponential TM prediction directly to unscaled simulation data. The rigorous result concerns the endpoint correlation $\PiConfCoarse$, observed on system-size-dependent time scales $c_N$ that grow exponentially with $N$~\cite{gayrard:19b}. Its limiting arcsine law depends on the chosen time scale as well as on the temperature. Consequently, the absence of a plateau in an accessible simulation window does not by itself establish a failure of asymptotic trap-like aging.

Our simulations identify a concrete difficulty in reaching this limit. All measured energy-based indicators of activated dynamics can be exceeded, while substantial departures and returns to the same configuration persist. Thus, the onset of activated dynamics does not establish that a simulation has reached the regime described by the asymptotic TM prediction. The discrepancies we observe remain compatible with the rigorous limit and indicate that the measured energy-based time scales are insufficient criteria for testing it.

The comparison also requires matching the observables. Li et al. use landscape-defined basins, merge return hops, and examine correlations between successive hopping times. These procedures differ from both our threshold-defined basin persistence and the endpoint correlation entering the theorem. Our measurements therefore do not directly invalidate their renewal test, but neither does that test establish that their aging observable has reached the rigorous asymptotic regime.

Finite-size corrections to barrier distributions may provide a useful description of accessible dynamics. Our point is that the numerical disagreement motivating such corrections does not establish a breakdown of asymptotic trap-like aging in the REM. Establishing the relation between the two descriptions requires controlling the observable, the treatment of returns, and the joint scaling of observation time and system size.

\subsection{Future work}
\subsubsection{TM-likeness of the Gaussian REM}
With the current available methods, the required time scales are out of reach. One way to obtain faster-decaying aging functions is to increase the value of $\omega$. Besides this, longer simulations are needed.
One possibility for reaching longer time scales can be a hybrid evolution, where one uses Gillespie when $E<E_\mathrm{th}$ (\textit{i.e.} when the time spent in the configuration would be long), and standard MC dynamics for $E>\Eth$, since for quick transitions it would be faster.
Another --probably more effective-- idea is to coarsen several Gillespie returns altogether. Gillespie dynamics saves us an exponential time factor by grouping altogether the rejected moves leaving a deep configuration. Ref.~\cite{baityjesi:18} argues that a time factor $\exp(\beta\sqrt{N/\log N})$ is lost by the simple fact that every time a local minimum is left, the system comes back to it $\mathcal{O}\left(\exp(\beta\sqrt{N/\log N})\right)$ times. One could use the Gillespie reasoning to group together any immediate returns to the original trap. In other words, instead of calculating the time until configuration $c_0$ is abandoned, one would calculate the time until configuration $c_0$ is abandoned and not immediately visited again, as done in Ref.~\cite{mason:04}.
In a system with $\beta=4$, $N=128$, this should lead to an improvement by approximately a $10^9$ factor. 
Once the numerical demonstration of TM-likeness of the REM is at reach, further work could be dedicated to demonstrating the TM-likeness (or lack thereof) of more complex models, such as the REM with correlated energy levels~\cite{baityjesi:18c} or even the $p$-spin model~\cite{stariolo:19,stariolo:20}.

\subsubsection{Characterize entropic transition in EREM}
In the off-equilibrium phase of the EREM, there is a transition from entropy- to energy-driven activated dynamics~\cite{carbone:22}. This transition was studied numerically, but system sizes were restricted to $N\leq24$. For larger sizes, reduced-memory dynamics were used, that we here showed to be inexact. We provided an implementation and a code that now allows to perform the analysis again, with exact numerical results instead of a dynamics biased by lack of memory.

Furthermore, the transition from entropy- to energy-driven activated dynamics in EREM was characterized numerically, but through a heuristic order parameter $\tfrac{\Er}{\Eth}$, which exhibited a first-order-like transition.
A formal theory for this transition should be at reach, which could provide such numerical study with a theory-grounded order parameter. For example, the transition could be characterized using the construction in Ref.~\cite{campo:20} [Fig. 3a and Eq.~(10)] or by measuring the instantaneous overlap between thermal configuration and its related inherent structure.\footnote{An inherent structure is the configuration which is reached by relaxing (\textit{i.e.} minimizing the energy of) an instantaneous configuration. In typical dynamics, several consecutive instantaneous configurations will have the same inherent structure.}

\subsubsection{Inherent structures in the (E)REM and concept of metabasin}
Inherent structures are used to understand the role of the potential energy landscape in glasses, and to connect models of structural glasses to simple models of activated dynamics such as the TM~\cite{corti:97,crisanti:00,doliwa:03,doliwa:03c,heuer:08,baityjesi:21,doliwa:03d}.
Since the landscape of glassy systems is less trivial that just a collection of competing traps, concepts such a that of metabasin (\textit{i.e.}, a collection of basins which dominates a local part of dynamics) must be used in order to rationalize results~\cite{doliwa:03d}, and even though observations on the inherent structures correlate with the onset of glassiness~\cite{debenedetti:01}, it is not fully clear to what information can be gathered on the landscape by inspecting the inherent structure dynamics. 
What we here showed is that, even in the REM, what appeared to be a full simulation of up to $10^{18}$ time steps, a time several orders of magnitude longer than most measured time scales, is actually still in a non-renewal regime. We were only able to assess this because we had at hand the right theory and observables for the REM. What can we state for models --\textit{e.g.} a Lennard Jones mixture-- about which we do not know the properties of the landscape? How can we be sure that metabasins, as defined in typical glass simulations~\cite{heuer:08}, correspond to traps?
What we saw here is that even if two local minima are not structurally correlated, they could still be correlated due to there being a finite probability of returning from one to the other. Therefore, typically used methods based on measuring overlaps~\cite{baityjesi:21} do not guarantee that two different minima belong to different metabasins.

One way to understand this is to study the inherent structure dynamics in the REM, and observe what this phenomenology looks like in a known model. Further studying it in the EREM can reveal even more knowledge, given the existence of an entropy-driven activated phase~\cite{carbone:22}, and given that more complex models of glasses present a combination of energy- and entropy-driven activation~\cite{heuer:08,stariolo:19,stariolo:20,baityjesi:21}.
In particular, metabasin structured dynamics is observed in models such as the $p$-spin at temperatures above the dynamical transition ($T>T_d$), where this is not expected~\cite{stariolo:19}. Studying inherent structures in the EREM at $\beta<2$ could reveal the mechanisms behind this unexpected behavior.

\section{Acknowledgements}
We thank Dr. Chuntian Cao and Dr. Tom Flynn, the scientists at Brookhaven National Laboratory (BNL), for their helpful discussions and collaboration. 
This project was supported in part by the U.S. Department of Energy, Office of Science, Office of Workforce Development for Teachers and Scientists (WDTS) under the Visiting Faculty Program (VFP). This research utilized computational resources from the Center for Functional Nanomaterials (a U.S. Department of Energy Office of Science User Facility), and the Scientific Data and Computing Center (a component of the Computational Science Initiative) at Brookhaven National Laboratory (BNL). This research also made use of the SciServer science platform (\url{www.sciserver.org}).
This work was partially supported by Ministerio de Ciencia, Innovación y Universidades (Spain) and by the European Regional Development Fund through grant no. PID2022-136374NB-C21  (MICIU/AEI/10.13039/501100011033/FEDER, UE).

\appendix
\section{Mean inherent-structure energy in the fresh-neighbor approximation}\label{app:eth-correction}
In the main text, we defined $\Eth$ as the lowest energy needed to escape a local minimum. Here, 
define it as the energy at which a steepest-descent minimization (a quench) from infinite temperature converges. We call this quantity $\Ethcorrected$.

\subsection{Fresh Energy Approximation}
We calculate $\Ethcorrected$ in what we call the \textit{fresh energies} approximation, \textit{i.e.} we replace the neighboring energies exposed at each step by a new independent sample of size $N$.

Let $\rho(E)$ be a generic energy density, with cumulative distribution defined in Eq.~\eqref{eq:cumulative} as $F(E)=\int_{-\infty}^{E}\rho(u)\,du$.
A generic minimum $Y_j$ is defined as
\begin{equation}
 Y_j=\min\{E_{j,1},\ldots,E_{j,N}\},\qquad j=0,1,\ldots,
\end{equation}
where all $E_{j,i}$ are independent with density $\rho(E)$.
Due to the fresh energy approximation, all minima are independent and identically distributed.

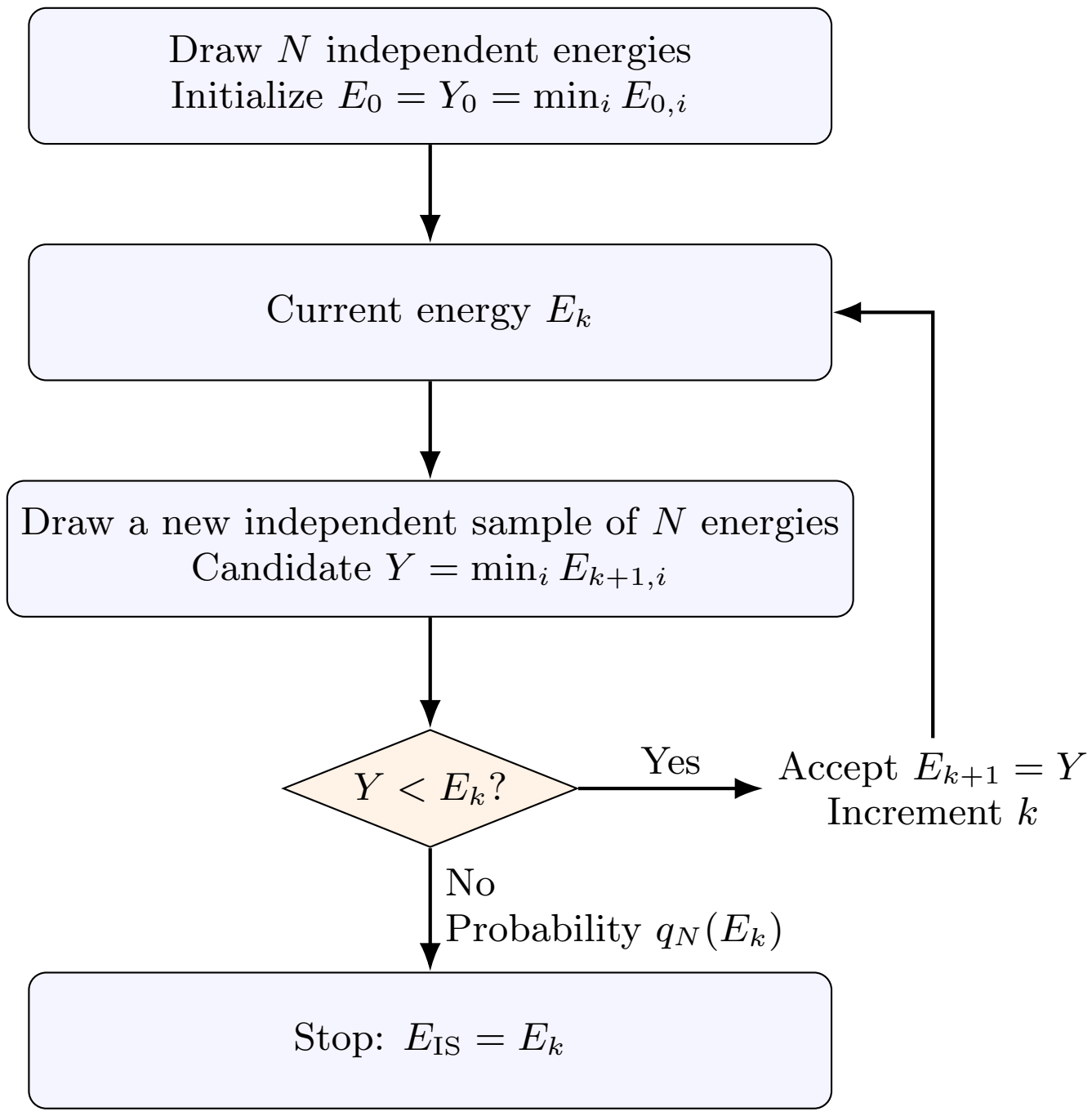
\begin{figure}[htb]
\centering
\begin{tikzpicture}[
 >=Latex,
 box/.style={draw,rounded corners,align=center,minimum width=65mm, minimum height=11mm,fill=blue!4},
decision/.style={draw,diamond,aspect=2.5,align=center,inner sep=2pt, fill=orange!10},
 arrow/.style={->,thick}, every node/.style={font=\small}]
 \node[box] (initial) {Draw $N$ independent energies\\
                       Initialize $E_0=Y_0=\min_i E_{0,i}$};
 \node[box,below=8mm of initial] (current) {Current energy $E_k$};
 \node[box,below=8mm of current] (draw) {Draw a new independent sample of $N$ energies\\
                                      Candidate $Y=\min_i E_{k+1,i}$};
 \node[decision,below=9mm of draw] (test) {$Y<E_k$?};
 \node[box,below=10mm of test] (stop) {Stop: $E_{\IS}=E_k$};
 \node[align=center,right=15mm of test] (update) {Accept $E_{k+1}=Y$\\
 Increment $k$};
 \draw[arrow] (initial)--(current);
 \draw[arrow] (current)--(draw);
 \draw[arrow] (draw)--(test);
 \draw[arrow] (test)--node[right,align=left]{No\\Probability $q_N(E_k)$}(stop);
 \draw[arrow] (test)--node[above]{Yes}(update);
 \draw[arrow] (update.north)--++(0mm,0)|-(current.east);
\end{tikzpicture}
\caption{Steepest descent in the fresh-energy approximation. Given $E_k$,
the stopping probability is $q_N(E_k)$ and the acceptance probability is
$1-q_N(E_k)$. Conditional on acceptance, the new energy has density
$f_N(y)/[1-q_N(E_k)]$ for $y<E_k$. All samples are independent; the current
energy is retained as a random variable throughout the calculation.}
\label{fig:iteration}
\end{figure}

Let us also define $q_N(E)$ as
the probability that a minimum has energy larger than $E$, which we can calculate as the probability that none of the $N$ neighbors has energy lower than $E$,
\begin{equation}\label{eq:q}
 q_N(E)=\Prob(Y_j>E)=[1-F(E)]^N\,.
\end{equation}
The probability that a minimum has energy smaller than $E$ is then $\overline{q}_N(E)=\Prob(Y_j<E)=1-q_N(E)$.
By derivating $\overline{q}_N(E)$ we can obtain the probability density function $f_N(E)$ of an energy minimum:
\begin{align}\notag
 f_N(E)=&\frac{d}{dE}\overline{q}_N(E)=\\\label{eq:f}
 =&-\frac{d}{dE}q_N(E)=N\rho(E)[1-F(E)]^{N-1}\,.
\end{align}
From any starting position, the first move will be towards the lowest-lying neighbor, so we initialize the descent at $E_0=Y_0$. At each subsequent step, the next
candidate minimum is accepted if it is lower than the current energy;
otherwise the descent terminates. Consequently, if $K$ is the number of
accepted moves after initialization, then
\begin{equation}
 Y_0>Y_1>\cdots>Y_K;\qquad Y_{K+1}\geq Y_K;
 \qquad E_{\IS}=Y_K.
\end{equation}
The iteration is illustrated in Fig.~\ref{fig:iteration}.

Because of the fresh-neighbor approximation, this construction is an approximation to descent on the quenched hypercube, not an exact
representation of it. Immediately after a genuine downhill move, the previous configuration is
a known higher-energy neighbor, 
leaving at most $N-1$ fresh neighbors; 
later neighborhoods
can also contain previously exposed configurations. Here these distinctions are neglected and a
fresh sample of size $N$ is used at every step. Initializing at $Y_0$ also idealizes the first move: a
uniformly selected starting configuration is already a local minimum with probability $1/(N + 1)$.
The formulas below are exact for the stated fresh-energy construction. Their accuracy for
hypercube descent requires a separate analysis of these approximations.

\subsection{Distribution of the terminal energy}
Let $r_k(E)\,dE$ be the probability that the descent reaches energy
$E\in[E,E+dE]$ after $k$ accepted moves beyond initialization. This is an
unnormalized density: its integral is the probability of reaching that step.

At step 0, the probability that the descent reaches an energy $E$ is the probability that there is a minimum at energy $E$,
\begin{equation}
 r_0(E)=f_N(E)\,.   
\end{equation}
The probability that a new step $k+1$ needs to be taken is the probability of having taken $k$ steps that have led to an energy $u$, times the probability that a new neighbor with lower energy exists:
\begin{equation}\label{eq:iteration}
 r_{k+1}(E)=f_N(E)\int_E^{\infty}r_k(u)\,du.
\end{equation}
Since $q_N'(E)=-f_N(E)$ [and thus $q_N(E)=\int_E^\infty f_N(u)du$], induction yields
\begin{equation}\label{eq:rk}
 r_k(E)=f_N(E)\frac{q_N(E)^k}{k!}.
\end{equation}
Equivalently, the $k$ preceding candidate minima must all lie above $E$
and occur in decreasing order. These events contribute $q_N(E)^k$ and
$1/k!$, respectively.

Given that the trajectory has reached $E$, it stops there with probability
$q_N(E)$. Summing over all possible numbers of accepted moves therefore gives
\begin{equation}\label{eq:terminal}
p_{\IS}(E)=\sum_{k=0}^{\infty}q_N(E)r_k(E)
 =f_N(E)q_N(E)e^{q_N(E)}.
\end{equation}
This density is normalized:
\begin{equation}
 \int_{-\infty}^{\infty}p_{\IS}(E)\,dE
 =\int_0^1 q e^q\,dq=1.
\end{equation}
In particular, the descent terminates almost surely. 
The number of accepted moves obeys
\begin{align}\notag
 \Prob(K\geq k)=&\int_{-\infty}^{\infty}r_k(E)dE=\\
               =&\frac{1}{(k+1)!}\,,
\end{align}
therefore,
\begin{equation}
 \Prob(K=k)=\frac{1}{(k+1)!}-\frac{1}{(k+2)!}.
\end{equation}

To calculate the average value of the inherent structure energy, we integrate Eq.~\eqref{eq:terminal}:
\begin{equation}
     \Ethcorrected
 =\int_{-\infty}^{\infty} E\, p_{\IS}(E) dE\,.
\end{equation}
Changing variables from $E$ to $q=q_N(E)$ we can also rewrite it as
\begin{equation}\label{eq:mean-general}
 \Ethcorrected
 =\int_0^1 F^{-1}\!\left(1-q^{1/N}\right)q e^q\,dq.
\end{equation}
Here, $F^{-1}$ denotes the quantile function, and $E=F^{-1}\!\left(1-q^{1/N}\right)$. In fact, by inverting Eq.~\eqref{eq:q}, one has $F(E)=1-q_N(E)^{\frac{1}{N}}$, and the inverse function of the cumulative is the quantile function $F^{-1}$.

\subsection{Exponential energies: EREM}
We now use the explicit form of the energy density $\rho(E)=\rhoexp(E)$ [Eq.~\eqref{eq:rhoexp}]. In this case, the quantile function is $F^{-1}(u)=\lambda^{-1}\log u$.
Eq.~\eqref{eq:mean-general} becomes
\begin{equation}\label{eq:erem-finite}
\Ethcorrected^\mathrm{EREM}
 =\frac1\lambda\int_0^1
 \log\!\left(1-q^{\frac{1}{N}}\right)q e^q\,dq.\\
\end{equation}
We now extract the large-$N$ behavior. By Taylor-expanding the term in the logarithm, we get $1-q^{1/N}=-\tfrac{\log(q)}{N}[1+\tfrac{\log(q)}{2N}+O(\tfrac{\log(q)^2}{N^2})]$, so Eq.~\eqref{eq:erem-finite} becomes
\begin{equation}\label{eq:erem-finite-Taylor}
\Ethcorrected^\mathrm{EREM}
 =\frac1\lambda\int_0^1
 \left(\log(\log\frac1q) - \log N \right)q e^q\,dq + O(N^{-1})\,.
\end{equation}
The integrated remainder is indeed $O(N^{-1})$, since
\begin{equation}
\frac{\log q}{N}
\leq
\log\!\left[
\frac{N(1-q^{1/N})}{-\log q}
\right]
\leq 0,
\qquad 0<q<1,
\end{equation}
and $\int_0^1 (-\log q)\,q e^q\,dq$ is finite.

Since $\int_0^1 q e^qdq=1$, this gives us
\begin{equation}\label{eq:erem-finite-final}
 \Ethcorrected^\mathrm{EREM}
 =-\frac{\log N+C}\lambda + O(\frac1N)\,,
\end{equation}
where
\begin{equation}
    C = -\int_0^1 \log(\log \frac1q)\, q e^q dq = 1.5321\ldots\,.
\end{equation}

For comparison, the initial minimum has mean $-H_N/\lambda$, where
$H_N=\log N+\gamma_{\mathrm E}+O(N^{-1})$. Further descent therefore lowers the mean energy by
$(C-\gamma_{\mathrm E})/\lambda=0.9548875736\ldots/\lambda+o(1)$.

\subsection{Gaussian energies: REM}
Now, we use the explicit form of the energy density $\rho(E)=\rhogauss(E)$ [Eq.~\eqref{eq:rhogauss}]. Since the distribution is Gaussian, we have 
\begin{equation}
 F(E)=\Phi(E/\sqrt N),
\end{equation}
where $\Phi$ is the standard normal cumulative distribution. 
Eq.~\eqref{eq:mean-general} becomes, in the case of the REM,
\begin{equation}\label{eq:rem-finite}
 \Ethcorrected^\mathrm{REM}
 =\sqrt N\int_0^1
 \Phi^{-1}\!\left(1-q^{1/N}\right)q e^q\,dq.
\end{equation}
Define the positive quantity
\begin{equation}
 b_N=-\Phi^{-1}(1/N)=\sqrt2\,\operatorname{erfc}^{-1}(2/N),
 \qquad N>2.
\end{equation}
For fixed $q$, the Gaussian tail expansion gives
\begin{equation}
 \Phi^{-1}\!\left(1-q^{1/N}\right)
 =-b_N+\frac{\log(-\log q )}{b_N}+o(b_N^{-1}).
\end{equation}
Averaging against $qe^qdq$ yields then
\begin{equation}\label{eq:rem-asymptotic}
 E_{\IS}
 =-\sqrt N\left[b_N+\frac{C}{b_N}+o(b_N^{-1})\right].
\end{equation}
The same constant $C$ appears because the descent depends only on energy
rankings; the energy distribution enters through its quantile function.
Equivalently, writing $a_N=\operatorname{erfc}^{-1}(2/N)$,
\begin{equation}
  E_{\IS}
 =-\sqrt{2N}\left[a_N+\frac{C}{2a_N}+o(a_N^{-1})\right].
\end{equation}
Using the leading Gaussian quantile expansion gives another useful form:
\begin{align}\notag
  E_{\IS} =&-\sqrt{2N\log N} +\\
 &+\sqrt{\frac{N}{2\log N}}
 \left[\frac{\log\log N+\log(4\pi)}2-C+o(1)\right].
\end{align}
For quantitative finite-$N$ comparisons, Eqs.~\eqref{eq:erem-finite}
and~\eqref{eq:rem-finite} avoid the additional asymptotic expansion. Neither
these quadratures nor the asymptotic formulas include corrections due to
reusing neighbors on the actual hypercube.

\begin{table*}[ht]
    \centering
    \begin{tabular}{c|cccc|c||c|cccc|c}
         model & $N$ & $\beta$ & $t_\mathrm{tot}$ & $\ntracers$ & $n_\mathrm{basins}$ & model & $N$ & $\beta$ & $t_\mathrm{tot}$ & $\ntracers$ & $n_\mathrm{basins}$ \\\hline\hline
         REM &  8 & 1.33 & $10^{8}$ & 1k & 319327 & EREM &  8 & 1.33 & $10^{8}$ & 10k &1483471\\
         REM & 16 & 1.33 & $10^{9}$ & 1k & 80387 & EREM & 16 & 1.33 & $10^{8}$ & 10k &155130\\
         REM & 24 & 1.33 & $10^{9}$ & 1k & 13000 & EREM & 24 & 1.33 & $10^{9}$ & 10k &287267\\
         REM & 48 & 1.33 & $10^{9}$ & 1k & 3831 & EREM & 48 & 1.33 & $10^{8}$ & 10k &30498\\
         REM & 96 & 1.33 & $10^{9}$ & 1k & 4518 & EREM & 96 & 1.33 & $10^{8}$ & 2k & 18594\\   
         REM & 128 & 1.33 & $10^{12}$ & 1k & 46005 & EREM &  128 & 1.33 & $10^{7}$ & 1k & 2710\\
         REM & 256 & 1.33 & $10^{9}$ & 1k & 2872 & EREM & - & - & - & - &\\\hline
         REM &  8 & 2 & $10^{8}$ & 1k & 102228 & EREM &  8 & 2 & $10^{8}$ & 5k &213210\\
         REM & 16 & 2 & $10^{9}$ & 1k & 9638 & EREM &  16 & 2 & $10^{8}$ & 3k &1875\\
         REM & 24 & 2 & $10^{12}$ & 1k & 110273 & EREM &  24 & 2 & $10^{9}$ & 6k &3588\\
         REM & 48 & 2 & $10^{10}$ & 1k & 25363 & EREM &  48 & 2 & $10^{10}$ & 3k &7958\\
         REM & 96 & 2 & $10^{11}$ & 1k & 99759 & EREM &  96 & 2 & $10^{10}$ & 3k &5820\\
         REM & 128 & 2 & $10^{13}$ & 1k & 373838 & EREM &  128 & 2 & $10^{10}$ & 6k & 3182\\
         REM & 256 & 2 & $10^{14}$ & 1k & 3132 & EREM & - & - & - & - &-\\\hline
         REM &  8 & 4 & $10^{9}$ & 1k & 189010 &  EREM &  8 & 4 & $10^{9}$ & 1k& 12813\\
         REM & 16 & 4 & $10^{9}$ & 7k & 65086 & EREM & 16 & 4 & $10^{9}$ & 1k &61\\
         REM & 24 & 4 & $10^{12}$ & 1k & 542796 & EREM & 24 & 4 & $10^{9}$ & 1k &50\\
         REM & 48 & 4 & $10^{12}$ & 1k & 290328 & EREM & 48 & 4 & $10^{12}$ & 1k &195\\
         REM & 96 & 4 & $10^{16}$ & 1k &235946& EREM & 96 & 4 & $10^{12}$ & 1k &164\\        
         REM & 128 & 4 & $10^{18}$ & 500 & 450796 & EREM &  128 & 4 & $10^{12}$ &2k &143\\
         REM & 256 & 4 & $10^{13}$ & 1k & 20722 & EREM & - & - & - & - &-\\\hline
    \end{tabular}
    \caption{Summary of the simulation parameters. $N$ is the number of spins, $\beta$ is the inverse temperature, $t_\mathrm{tot}$ is the total number of timesteps targeted in the simulation (because of Gillespie dynamics, runs can go longer than this), $n_\mathrm{sam}$ is the number of samples. The quantity $n_\mathrm{basins}$ is not a parameter of the simulations, but rather the average number of basin transitions that occurred during the entire simulation. A basin transition is an event in which one passes from $E<\Eth$ to $E>\Eth$, with repeated visits to the same basin counting as different events.}
\label{tab:simulations}
\end{table*}

\section{Simulations Parameters}\label{app:sim}
In Tab.~\ref{tab:simulations} we report the parameters of our numerical simulations for the REM and EREM models: the system size $N$, the inverse temperature $\beta$, the total number of time steps $t_\mathrm{tot}$, and the number of simulated samples $n_\mathrm{sam}$ (each run is on a new realization of the energy levels). For each set of parameters, we also report the average total number of basins that were visited during the simulations. In this case, basins are defined dynamically as in Ref.~\cite{baityjesi:18}, as sets of configurations with $E<\Eth$, which are visited while remaining below $\Eth$.

\section{Energy}\label{app:energy}
\begin{figure}[H]
    \centering
    \includegraphics[width=0.98\columnwidth]{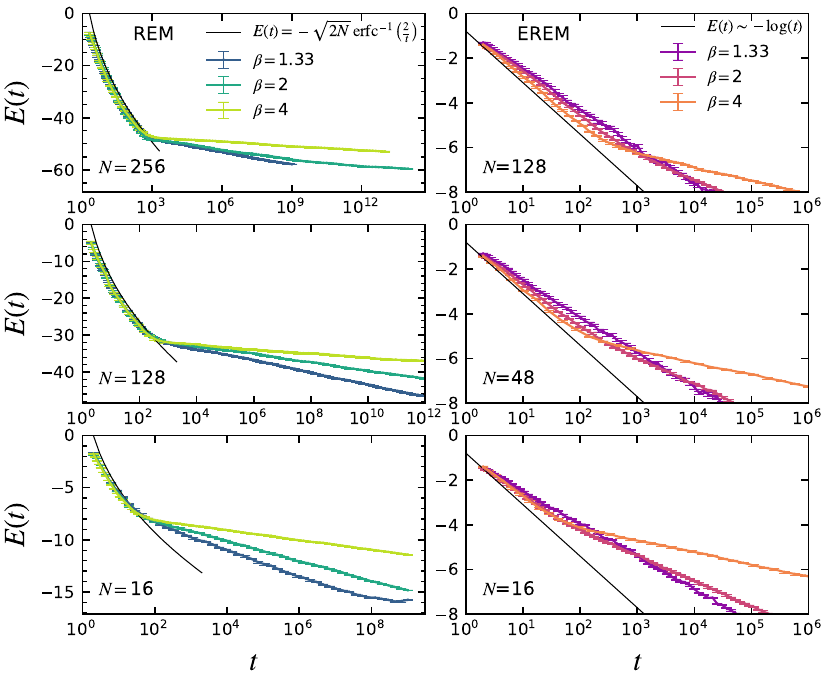}
    \caption{Energy $E(t)$ at short times at $\beta =1.33$, $2$, and $4$ for REM (left) and EREM (right). \textbf{Left}: $E_{\rm REM}(t)$ with spin sizes $N=256, 128$ and $16$ from top to bottom. The black fitting curves represent $E(t)=-\sqrt{2N}\,\operatorname{erfc}^{-1}\left(\frac{2}{t}\right)$ [Eq.~\eqref{eq:et-diff-rem} with finite $t$]. \textbf{Right}: $E_{\rm EREM}(t)$  with spin sizes $N=128, 48$ and $16$ from top to bottom. The black fitting curves are given by $E(t)=-\log(t)-0.8$ [Eq.~\eqref{eq:et-diff-erem}]. 
    } \label{fig:energy_short}
\end{figure}

\begin{figure}[H]
    \centering
    \includegraphics[width=0.98\columnwidth]{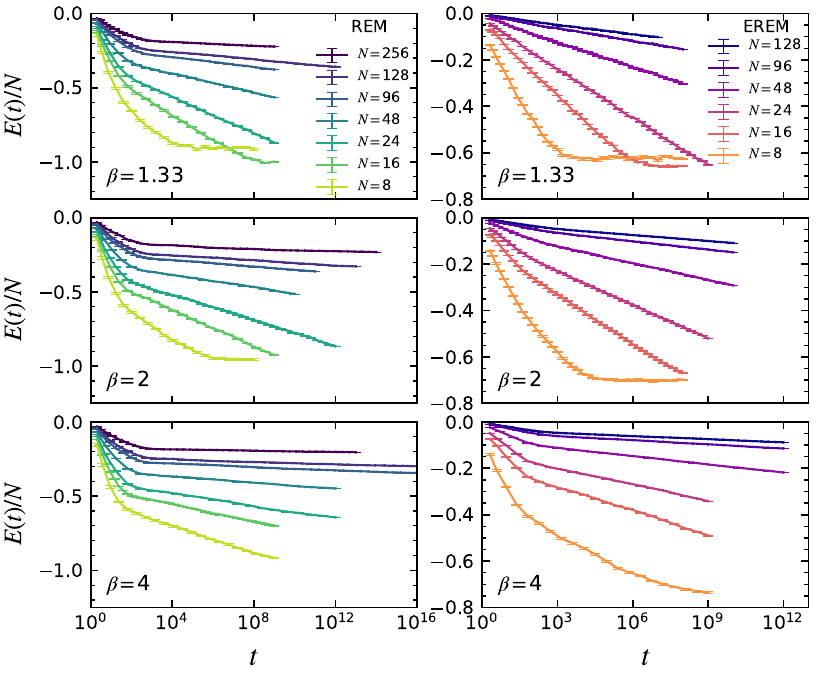}
    \caption{Intensive energy, $E(t)/N$, as a function of time $t$ for the REM (left) and the EREM (right). From top to bottom, the temperature $T=1/\beta$ decreases. Darker colors correspond to larger spin sizes. 
}
    \label{fig:energy_intensive}
\end{figure}

In this section, we show different visualizations of the energy $E(t)$.
In Fig.~\ref{fig:energy_short}, we show short-time fits of $E(t)$, using Eqs.~\eqref{eq:et-diff-erem} and~\eqref{eq:et-diff-rem}.
As the system size increases, the analytic short-time predictions match the data at low temperature and for large spin-size systems.\\ 
In Fig.~\ref{fig:energy_intensive}, we show $E(t)/N$ for the full simulation time.

\section{Aging Functions}\label{app:aging}
\begin{figure}[H]
    \centering
    \includegraphics[width=0.98\columnwidth]{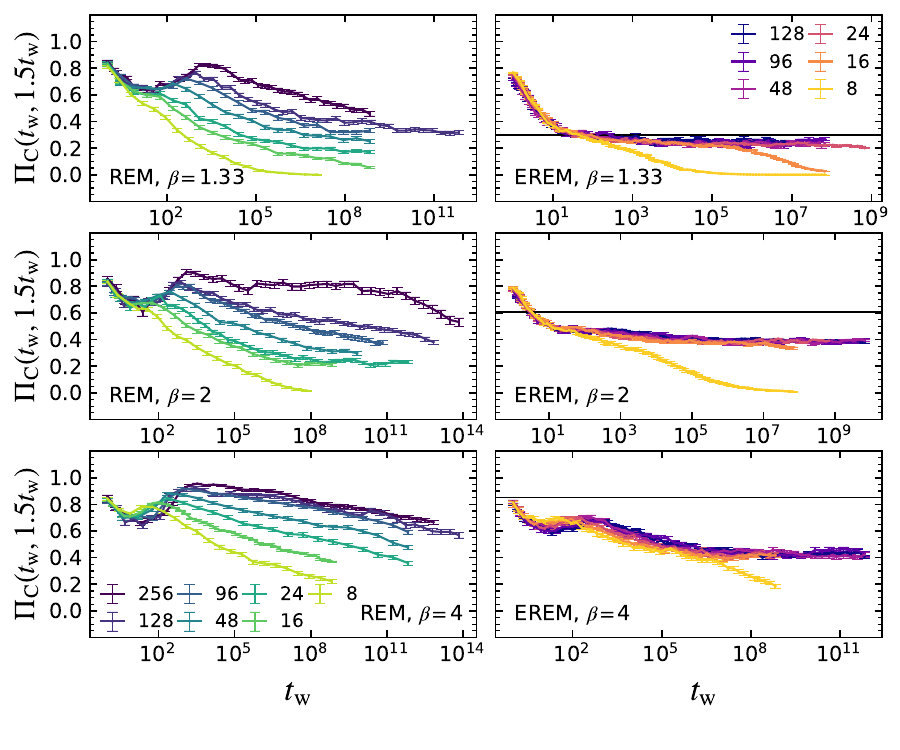}
    \caption{The aging function $\PiConf(\tw, 1.5\tw)$ for the REM (left) and EREM (right) at $\beta=1.33$ (top), 2 (middle), 4 (bottom). The horizontal lines on the right hand side indicate the asymptotic value predicted by the arcsine law.
    }
    \label{fig:aging_conf}
\end{figure}

In Fig.~\ref{fig:aging_conf}, we show $\PiConf(\tw,1.5\tw)$, for REM and EREM, at all the simulated system sizes and temperatures. 

\begin{figure}[H]
    \centering
    \includegraphics[width=0.98\columnwidth]{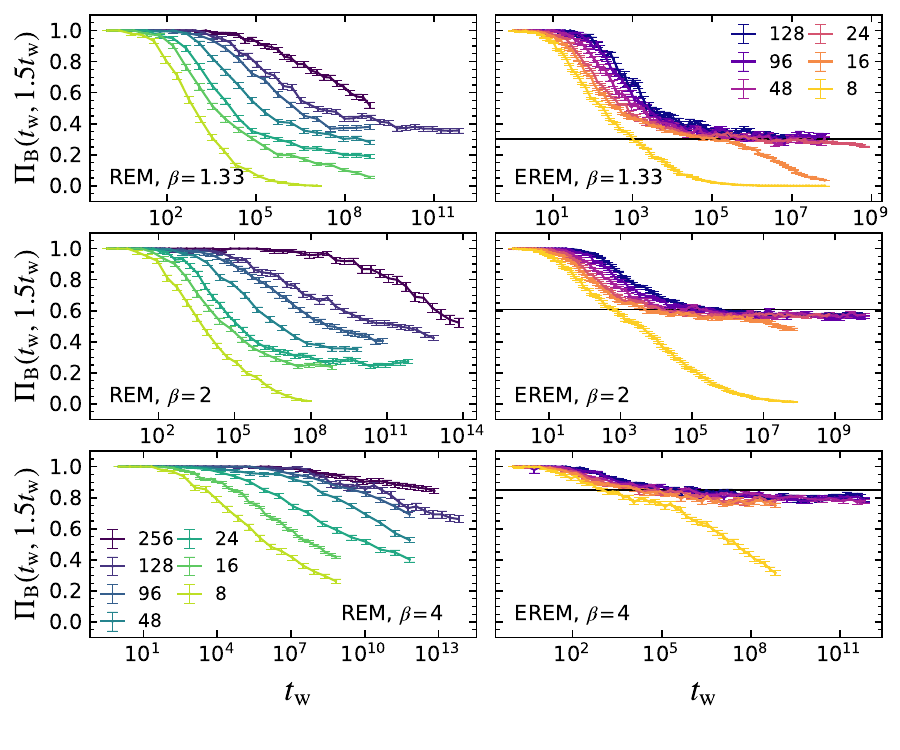}
    \caption{The aging function $\PiBasin(\tw, 1.5\tw)$ for the REM (left) and EREM (right) at $\beta=1.33$ (top), 2 (middle), 4 (bottom). The horizontal lines on the right hand side indicate the asymptotic value predicted by the arcsine law.
    }
    \label{fig:aging_basin}
\end{figure}

In Fig.~\ref{fig:aging_basin}, we show $\PiBasin(\tw,1.5\tw)$, for REM and EREM, at all the simulated system sizes and temperatures. 

\begin{figure}[H]
    \centering
    \includegraphics[width=0.98\columnwidth]{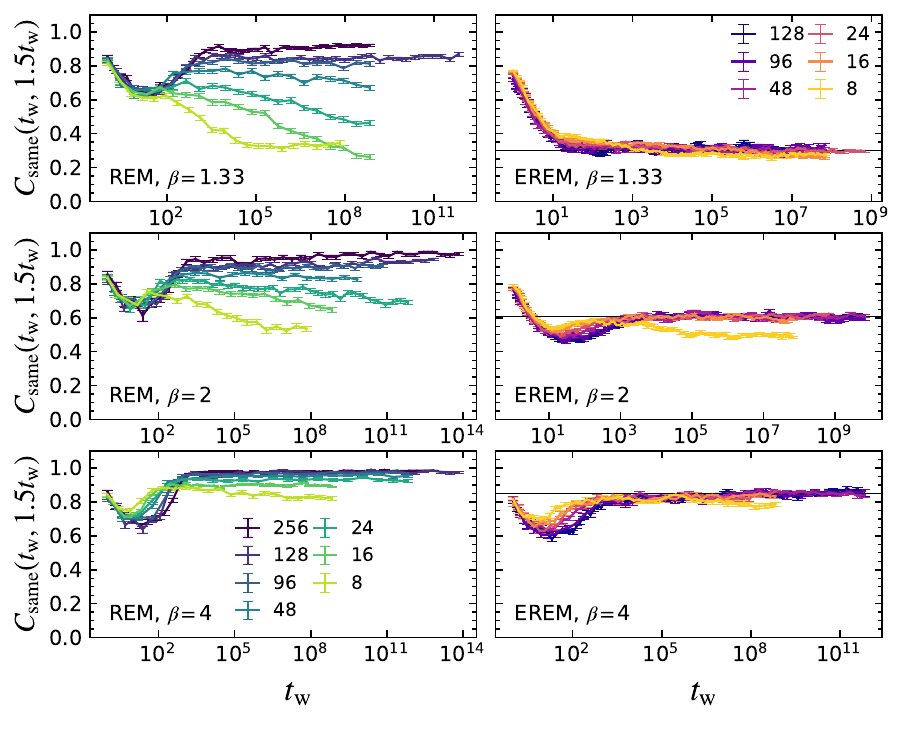}
    \caption{The aging function $\PiConfCoarse(\tw, 1.5\tw)$ for the REM (left) and EREM (right) at $\beta=1.33$ (top), 2 (middle), 4 (bottom). The horizontal lines on the right hand side indicate the asymptotic value predicted by the arcsine law.
    }
    \label{fig:aging_confcoarse}
\end{figure}

In Fig.~\ref{fig:aging_confcoarse}, we show $\PiConfCoarse(\tw,1.5\tw)$, for REM and EREM, at all the simulated system sizes and temperatures. 
In the EREM, the curves converge to the value predicted by the arcsine law. In the REM,
aside from small $N$ and high temperatures, the curves remain stuck at values close to 1.

\begin{figure}[H]
    \centering
    \includegraphics[width=0.49\columnwidth]{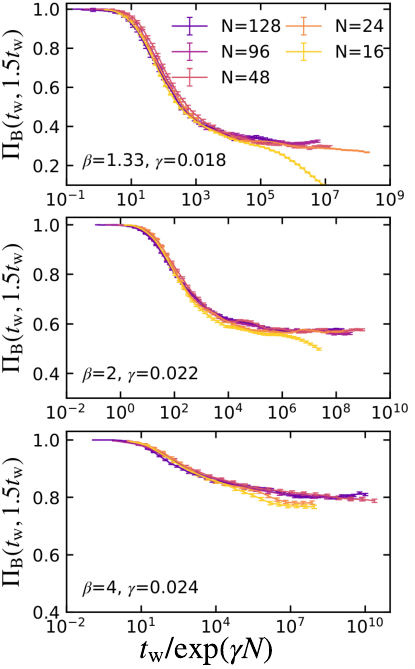}
    \includegraphics[width=0.49\columnwidth]{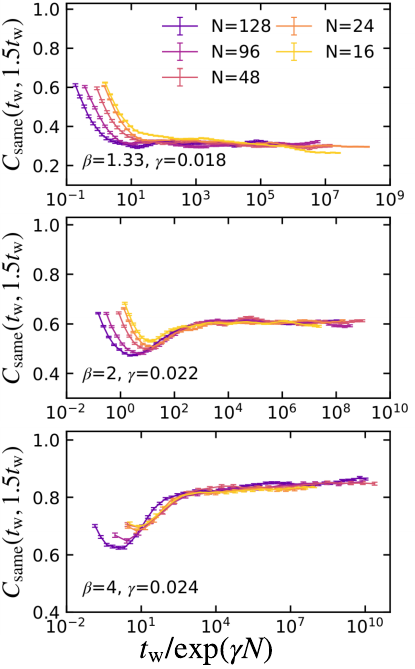}
    \caption{Aging functions $\PiBasin$ (left) and $\PiConfCoarse$ (right), for temperatures $\beta=1.33$ (top), 2 (middle) and 4 (bottom) {in the EREM}. The $x$ axis is rescaled by $\exp(\gamma N)$. The values of $\gamma$ are $\gamma= 0.018$ at $\beta=1.33$, $\gamma= 0.022$ at $\beta=2$ and $\gamma= 0.024$ at $\beta=4$. For visual purposes, the curves are smoothed, as explained in the caption of Fig.~\ref{fig:agingrescaleGREM}.
    }
    \label{fig:agingrescaleEREM}
\end{figure}

In Fig.~\ref{fig:agingrescaleEREM}, we show $\PiBasin(\tw,1.5\tw)$ and $\PiConfCoarse(\tw,1.5\tw)$ in the EREM, with the time on the $x$ axis rescaled by an exponential factor $\exp(\gamma N)$. The rescaling quantity $\gamma$ is obtained by  collapsing the curves for $\PiBasin$. While we see that the $\PiBasin$ curves can collapse well, using the same value of $\gamma$ for $\PiConfCoarse$ does not give a perfect collapse for short times (since the curves are flat at long times, the collapse at long times is trivial). We take this as an indication that the two aging functions are acting on different time scales, which means that the time scale for leaving a basin is different from that required to achieve renewal.

\begin{figure*}[!htb]
    \centering
    \includegraphics[width=0.95\textwidth]{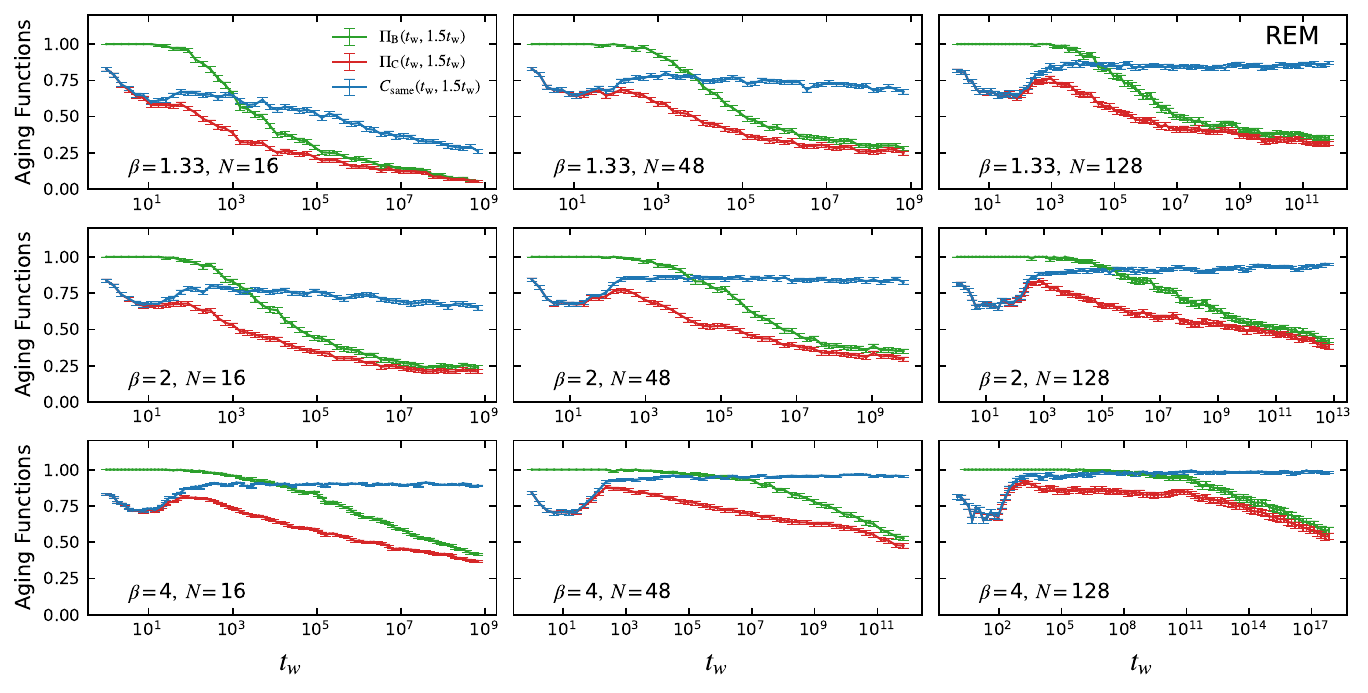}
    \caption{Comparison of the three aging functions, $\PiBasin(\tw,1.5\tw)$ (green), $\PiConf(\tw,1.5\tw)$ (red) and $\PiConfCoarse(\tw,1.5\tw)$ (blue), for the REM at different $\beta$ with different $N$. Each row corresponds to the same temperature, while each column corresponds to the same system size. 
    }
    \label{fig:agingcompareGREM}
\end{figure*}

In Fig.~\ref{fig:agingcompareGREM}, we show a comparison between the three different aging functions in the REM, at all the simulated system sizes and temperatures. 
The basin and the configuration aging functions, $\PiBasin$ and $\PiConf$ converge at long $\tw$. This suggests that, at long times, very deep configurations are found, and the system spends the vast majority of the time at the bottom of the basins.

\section{Cache usage}\label{app:cache}
\begin{figure}[!htb]
    \centering
    \includegraphics[width=0.98\columnwidth]{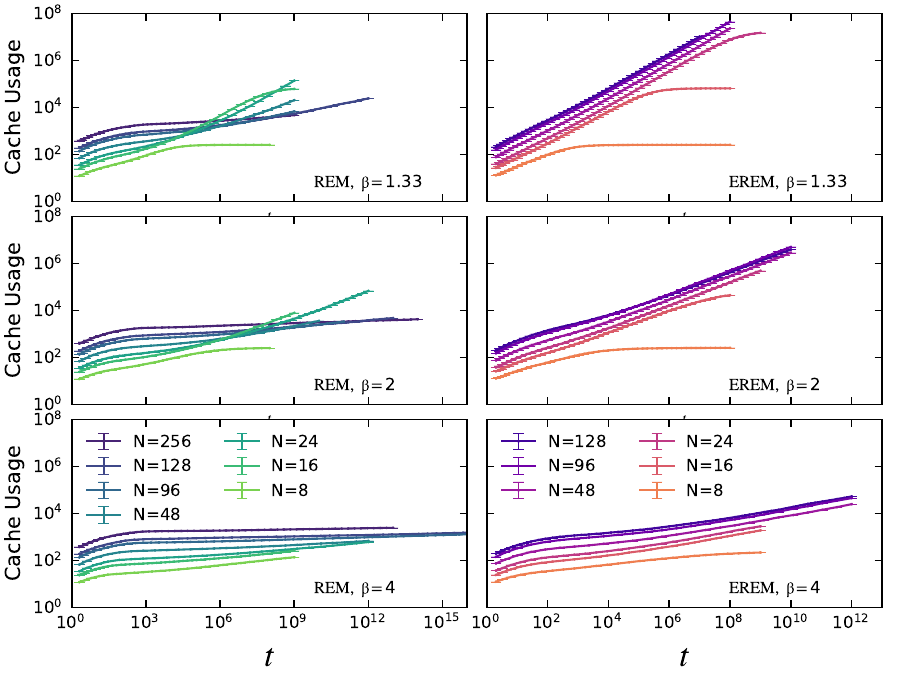}
    \caption{The Cache usage of REM (left) and of EREM (right), at three different inverse temperatures $\beta=1.33, 2, 4$.
    }
    \label{fig:CacheUsage}
\end{figure}

\begin{figure}[H]
    \centering
    \includegraphics[width=0.98\columnwidth]{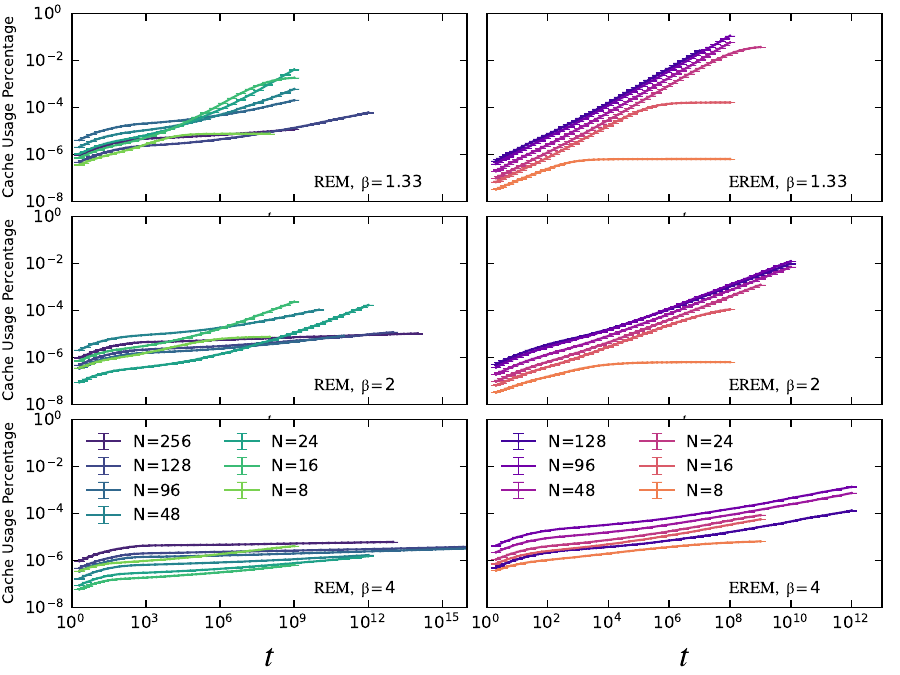}
    \caption{The Cache usage of REM (left) and of EREM (right), at three different inverse temperatures $\beta=1.33, 2, 4$. This figure carries the same information as Fig.~\ref{fig:CacheUsage}, but is expressed as a percentage of the total allocated cache, which varies from run to run. The cache usage reaches at most 10\% of the total available memory.
    }
    \label{fig:CacheUsagePercent}
\end{figure}

Figs.~\ref{fig:CacheUsage} and~\ref{fig:CacheUsagePercent} show the amount of memory used to store already-visited configurations in the REM and EREM. We report it both in terms of absolute usage (Fig.~\ref{fig:CacheUsage}) -- as a measurement of the number of configurations seen during a run -- and in terms of percentage of used cache (Fig.~\ref{fig:CacheUsagePercent}) -- to ensure that the cache was never saturated during our runs.
Cache saturation is relevant since, once the cache is saturated, our algorithm needs to start forgetting previously visited configurations, thus losing exactness. We note that:
\begin{itemize}
    \item The cache usage is higher in the EREM than in the REM. This is consistent with the REM dynamics being more constrained to a low-dimensional space, with more returns to previously visited configurations (thus, slower exploration of the phase space),   
    due to the diverging energy gap between neighboring configurations.
    \item Cache usage is higher at high temperatures. This is consistent with more short visits to high-energy configurations, which require storing new energies.
    \item Our runs only use a small percentage of the maximum available cache. For the REM, the cache usage is well below 1\%, while it reaches 10\% in the EREM. This means that the dynamics of our algorithm is exact. It also means that, especially in the REM, where the cache usage grows slowly, we could afford simulating much larger system sizes without incurring in cache saturation.
\end{itemize}

\bibliographystyle{apsrev4-1}
\bibliography{marco}

\end{document}